\documentclass[aps,prl,reprint,superscriptaddress,amsmath,amssymb,longbibliography,floatfix]{revtex4-2}

\usepackage{graphicx}        
\graphicspath{{figures/}}    
\usepackage{dcolumn}         
\usepackage{bm}              
\usepackage[colorlinks=true, allcolors=blue]{hyperref}

\newcommand{\prlhead}[1]{\textit{#1}---\ignorespaces}

\newcommand{\emappendix}[2][]{\par\refstepcounter{section}%
  \if\relax\detokenize{#1}\relax\else\label{#1}\fi
  \textit{\appendixname~\thesection: #2}---\ignorespaces}

\usepackage{amsthm}
\usepackage{mathrsfs}
\usepackage{mathtools}
\usepackage{mathbbol}
\usepackage{amsmath,amssymb,amsfonts}
\usepackage{nicefrac}
\usepackage{tikz}
\usepackage{centernot}
\usepackage[utf8]{inputenc}
\usepackage[english]{babel}
\usepackage[noend]{algpseudocode} 
\algrenewcommand\algorithmicrequire{\textbf{Input:}}
\algrenewcommand\algorithmicensure{\textbf{Output:}}

\newcommand{\ket}[1]{\lvert #1\rangle}

\newcommand{\Tr}{\operatorname{Tr}}
\newcommand{\vv}{\mathbf{v}}

\begin{document}

\title{Systematic Elimination of Sloppiness in Quantum Metrology}

% Singular Quantum Metrology 
% Quantum Estimation beyond singularities 
% Systematic Singularity Removal in Quantum Estimation
% Overcoming Singularities in Quantum Metrology
% Systematic Quantum Sloppiness Removal

\author{Simone Cavazzoni}
\email{simone.cavazzoni@kaist.ac.kr}
\affiliation{Department of Physics, Korea Advanced Institute of Science and Technology, Daejeon 34141, Korea}

\author{Paolo Bordone}
\email{paolo.bordone@unimore.it}
\affiliation{Dipartimento di Scienze Fisiche, Informatiche e Matematiche, Universit\`{a} di Modena e Reggio Emilia, I-41125 Modena, Italy}

\author{Matteo G. A. Paris}
\email{matteo.paris@fisica.unimi.it, corresponding author}
\affiliation{Dipartimento di Fisica, Universit\`{a} di Milano, I-20133 Milano, Italy}
%\affiliation{INFN, Sezione di Milano, I-20133 Milano, Italy}

\author{Changhun Oh}
\email{changhun0218@gmail.com}
\affiliation{Department of Physics, Korea Advanced Institute of Science and Technology, Daejeon 34141, Korea}

\date{\today}

\begin{abstract}

Multiparameter quantum metrology aims to simultaneously estimate multiple physical parameters encoded in a quantum state. However, the interplay among these parameters can render their individual effects indistinguishable, giving rise to a phenomenon known as sloppiness. This lack of distinguishability manifests as a singular quantum Fisher information matrix. In this Letter, we propose a general method for removing sloppiness in quantum metrology using external controls and quantify the required resources. We show that suitably chosen controls can restore parameter identifiability either within a single setting or by combining multiple settings, each of which remains individually sloppy. We demonstrate the validity of our protocol with applications ranging from agnostic quantum thermometry and self-calibrating quantum gates to source localization and many-body quantum Hamiltonians. Our framework unifies and extends existing strategies for removing sloppiness and provides a systematic way to identify suitable controls across diverse quantum systems.

\end{abstract}

\maketitle

\prlhead{Introduction} Quantum metrology takes advantage of quantum resources to improve precision in parameter estimation \cite{Helstrom1976, PARIS_2009, Giovannetti2011, Degen2017}. Despite its roots in single-parameter estimation, relevant applications of quantum metrology involve quantum statistical models with several unknown parameters to be estimated simultaneously. %Ultimately, in almost all realistic physical systems, %from thermometry to source localization and in the characterization of many-body quantum systems, several parameters have to be simultaneously estimated, and 
In this framework, the ultimate precision is set by the inverse of the quantum Fisher information matrix (QFIM), through the multiparameter quantum Cram\'er--Rao bound \cite{Liu2020, Albarelli2020}. Two main limitations may prevent achieving this precision bound. The first is the incompatibility among optimal measurements for different parameters \cite{Ragy2016, Carollo2019}, which reduces the precision of simultaneous parameter estimation compared to separate estimation.  The second, and often more severe, limitation is the QFIM's singularity, which can preclude simultaneous estimation of all parameters.
Such singularities arise when variations in specific parameters do not alter the quantum state. Extending the terminology adopted in classical systems \cite{Gutenkunst2007, Machta2013, Transtrum2015} to this singular limit,  such models are usually referred to as \emph{sloppy}. 

Sloppiness is a ubiquitous feature of a wide range of physical systems. A thermal probe with an energy gap $\Delta$ at temperature $T$ depends only on $\Delta/T$, while a unitary evolution reveals only the accumulated phase $gt$. In the same way, the state of many-body quantum systems can also depend on an effective combination of parameters \cite{Cavazzoni_2024}. Strategies tailored to specific settings have been analyzed, ranging from information scrambling procedures in sequential encodings \cite{Frigerio2025, Sharma2025, He2025} to exploiting correlations in sequential measurements \cite{Yang2025}. Related ideas have been computationally explored for sloppy classical models \cite{Apgar2010}. Nevertheless, a unique theoretical framework that accounts for the resources required and the criteria related to when and how a sloppy model can be made identifiable is still missing. 

In this Letter, we formulate the removal of sloppiness as a problem of quantum experimental design. 
We identify sloppiness with the presence of \emph{blind directions} in parameter space along which the quantum state remains unchanged % to first order 
(see \cite{SM} Sec.~S2A). We then show that a set of control settings restores local identifiability if and only if the corresponding models share no blind direction. Based on this principle, we unify and extend existing strategies and develop a general algorithm to identify the controls and resources required to eliminate sloppiness. Unlike previous strategies such as scrambling \cite{He2025}, this procedure may require only a known shift in the parameter, rather than full control over the state or intermediate controls, thereby extending its applicability to equilibrium states. 

We then illustrate the protocol with four paradigmatic examples: (i) gap-agnostic quantum thermometry, (ii) self-calibrating estimation of a coupling and an interaction time, (iii) the localization of a source with a network of sensors; and (iv) the study of a many-body critical Hamiltonian and a commuting Ising chain with GHZ probes. Additional examples and all the detailed derivations may be found in the Supplemental Material.

\prlhead{Sloppiness and its Removal} Consider a quantum statistical model $\rho(\boldsymbol\theta)$, defined by $p$ parameters, with $\boldsymbol\theta\in\mathbb{R}^p$. The QFIM, 
\begin{equation}
    \label{eq:quantum_fisher_information_matrix}
    \mathcal{I}(\boldsymbol{\theta})_{ab} = \mathcal{I}_{ab} = \hbox{Tr}\left[\rho\frac{\mathcal{L}_{a}\mathcal{L}_{b}+\mathcal{L}_{b}\mathcal{L}_{a}}{2}\right] \, ,
\end{equation}
defines the amount of information on the parameters $\boldsymbol{\theta}$ carried by the statistical model. $\mathcal{L}_a$, namely the symmetric logarithmic derivatives (SLDs), are the Hermitian operators implicitly defined by $\partial_{\theta_{a}} \rho({\boldsymbol{\theta}}) = \partial_a \rho({\boldsymbol{\theta}}) = \frac{1}{2}\{\rho({\boldsymbol{\theta}}),\mathcal{L}_a\}$ and identify the optimal spectral measurement to estimate the parameter $\theta_{a}$. If the state is defined by $p$ parameters, the QFIM is a $p \times p$ symmetric positive semi-definite matrix. Its eigenvalues indicate how the state varies along the directions defined by its eigenvectors. When one or more eigenvalues are identically null, i.e., $\mathcal{I}(\boldsymbol\theta)\mathbf{v}=0$, the model locally depends on $q=\operatorname{rank}\mathcal{I}<p$ effective parameters, as a variation of the parameters along the unitary direction $\vv$ does not lead to a state change $\partial_{\mathbf v}\rho=0$ (see \cite{SM} Sec.S2A). These directions are blind to parameter changes and can be considered model metrological symmetries, as observed in Bayesian metrology \cite{Mihailescu2026}. 

To remove sloppiness, we introduce a family of models $\rho_c(\boldsymbol\theta)$ labeled with a known control $c$ that eliminate all possible blind directions. The control $c$ may be a shift in parameters, a rescaling, an additional Hamiltonian term, a scrambling operation, an interrogation time, the position of the sensor, or any other control available within the experimental platform that modifies the statistical model. Our design $\mu$ then assigns a fraction $\mu_c$ of the $N$ probes, or experimental realizations, to each control $c$, $\varrho_{\mu}(\boldsymbol\theta)=\bigotimes_{c}\rho_{c}(\boldsymbol\theta)^{\otimes\mu_cN}$. Because of its additivity, the QFIM of the protocol per probe use reads
\begin{equation}
  \label{eq:design QFIM main}
  \mathcal{I}_\mu(\boldsymbol\theta)=\sum_c\mu_c\,\mathcal{I}_c(\boldsymbol\theta) \, .
\end{equation}
Since QFIMs are positive semi-definite, the kernel of $\mathcal{I}_\mu$ is the intersection of their kernels, and the design removes the sloppiness if and only if
\begin{equation}
  \label{eq:criterion main}
  \bigcap_{c\,:\,\mu_c>0}\ker\mathcal{I}_c(\boldsymbol\theta)=\{0\},
\end{equation}
i.e., if locally the QFIM $\mathcal{I}_\mu(\boldsymbol\theta)$ does not have any blind directions. As the rank of a sum cannot exceed the sum of the ranks, this requires 
\begin{equation}
  \label{eq:nmin main}
  n \geq n_{\min}=\Big\lceil\frac{p}{\max_c\operatorname{rank}\mathcal{I}_c}\Big\rceil
\end{equation}
distinct settings. Directly from the definition of our protocol, two classes of designs arise: single- and multi-setting. In single-setting designs, one control already makes $\mathcal{I}_c$ invertible, as for scrambling \cite{Frigerio2025}. In multi-setting designs, each setting remains sloppy, but combining different sloppy designs can still remove the singularities of the QFIM according to Eqs.\eqref{eq:design QFIM main} and \eqref{eq:criterion main}. For a fair comparison across different settings, each procedure is allocated $M=N/n$ measurements. 

Independent of the class of the setting, according to perturbation theory, we can quantify the resource needed to remove the singularity of the QFIM, when the control $c$ can be expressed in terms of the strength of a perturbation $\epsilon$ as $\rho_{\epsilon}(\boldsymbol{\theta})$. For a state $\rho(\boldsymbol{\theta})$ with a single blind direction $\vv$, let $X=\partial_\epsilon\partial_{\mathbf v}\rho_\epsilon(\boldsymbol{\theta})|_{\epsilon=0}$ be the mixed derivative of the experimental design along $\mathbf{v}$ and the strength $\epsilon$ of the control $c$. $X$ naturally splits into $X_\parallel$ and $X_\perp$, its components parallel and orthogonal, in the SLD metric, to the tangent space $\mathrm{span}\{\partial_a\rho\}$. If a fraction $\nu$ of the probe uses is devoted to the controlled setting (see \cite{SM} Sec.2F),
\begin{equation}
  \label{eq:perturbative main}
  \lambda_{\min}(\mathcal{I}_\mu)=\nu\,\epsilon^2\Big[\|X_\perp\|^2+(1-\nu)\|X_\parallel\|^2\Big]+O(\epsilon^3) \, ,
\end{equation}
with $\|X\|^2=\Tr(X\,\mathcal{L}_X)$. In the perturbative expansion provided, the information along the former blind direction scales quadratically with the perturbation strength $\vv^T \mathcal{I}_{\mu}(\boldsymbol{\theta}) \vv = \nu \epsilon^2 (\|X_\perp\|^2 + \|X_\parallel\|^2) + O(\epsilon^3)$, thereby quantifying the resources needed to remove sloppiness. Eq.\eqref{eq:perturbative main} also unveils the origin of the different settings. A single-setting design breaks the singularity of the QFIM through $X_\perp$, while $X_\parallel$ contributes only in combination with the uncontrolled setting ($\nu \neq 0,1$). Exact results are provided in the text for some specific examples, and the generalization of the protocol beyond perturbative analysis and to multiple blind directions is provided in the Supplementary Material (see \cite{SM} Sec.~S2F).

As a remark, we stress that our protocol is focused on the systematic removal of sloppiness and does not resolve the incompatibility among the optimal measurements associated with the parameters $\theta_{a}$. The Uhlmann curvature that governs incompatibility \cite{Carollo2019}, $\mathcal{U}_{ab}=\Tr(\rho[\mathcal{L}_a,\mathcal{L}_b])/2i$, is additive as well and follows a similar equation to Eq.\eqref{eq:design QFIM main}: the extended design inherits the compatibility of its components. The precision that can be achieved with collective measurements \cite{Albarelli2020} is dictated by the Holevo bound $C_{\rm H}$, which itself satisfies the chain of inequalities $\Tr\left[W\mathcal{I}^{-1}\right] \leq C_{\rm H}
    \leq \Tr\left[W\mathcal{I}^{-1}\right]
    + \left\|\sqrt{W}\,\mathcal{I}^{-1}\mathcal{U}\,\mathcal{I}^{-1}\sqrt{W}\right\|_1 
    \leq \left(1+\mathcal{R}\right)\Tr\left[W\mathcal{I}^{-1}\right]$, 
where $W$ is a generic weight matrix, $\|\cdot\|_1$ denotes trace norm, and 
$\mathcal{R}$ is the largest modulus of the eigenvalues of the matrix $i\,\mathcal{I}^{-1}\mathcal{U}$ ($0\leq\mathcal{R}\leq1$), which quantifies the incompatibility of the model independently of the weight matrix \cite{Carollo2019}.

\prlhead{General method and Effective Parameters} Which controls can remove sloppiness depends on how the parameters combine into effective parameters. In fact, a state may depend on the sum of parameters, their product, or other combinations. Some combinations are more common than others. For example, sums of parameters, such as $x=\sum_ia_i\theta_i$, happen when we have the application of phases in series \cite{Frigerio2025}; products and ratios, $x=\prod_i\theta_i^{\gamma_i}$, as $gt$, $\Delta/T$, happen in thermal probes or in unitary encodings, as discussed in the Introduction. Based on these combinations, different parameter encodings can be treated according to a suitable coordinate change (see \cite{SM} Sec.2A). More complicated parameter dependence, such as the position of an external source, is a nontrivial example and will be discussed. As we will show, different encodings need different controls to remove sloppiness: a control removes the blind direction $\mathbf{v}$ if and only if it makes a variation in $\mathbf{v}$ detectable (see \cite{SM} Sec.~S2C). 

The above considerations lead to the formulation of a general \emph{Algorithm} for systematic removal of sloppiness from \emph{any} quantum system. The inputs are the model $\rho(\boldsymbol\theta)$, a working point $\boldsymbol\theta_0$, i.e.\ a prior estimate, the known controls $\mathcal{C}$ available on the platform, and a weight matrix $W>0$. The outputs are the non-sloppy model defined by the controls $c$ and the fraction $\mu_{c}$ with strength $\epsilon_c$. 
\par
\noindent\begin{minipage}{\columnwidth}\raggedright
\vspace{4pt}\hrule height 0.8pt\vspace{3pt}
\noindent\textbf{Algorithm :} Systematic Elimination of Sloppiness\par
\vspace{3pt}\hrule height 0.4pt\vspace{2pt}
\begin{algorithmic}[1]
\Require Sloppy model $\rho(\boldsymbol\theta)$, $\boldsymbol\theta_0$, controls $\mathcal{C}$, weights $W$
\State \textit{Diagnose:} compute $\mathcal{I}(\boldsymbol\theta_0)$; if it is invertible, stop: the model is not sloppy.
\State \textit{Identify the kernel:} find $K=\ker\mathcal{I}(\boldsymbol\theta)$ and the blind direction(s) in Bures metric.
\State \textit{Screen the controls:} among the known controls, keep those that make at least one direction $\vv$ in the kernel detectable (see \cite{SM} Sec.~S2C); for perturbative controls, use $X_\perp$ and $X_\parallel$ [Eq.~\eqref{eq:perturbative main}].
\item[\alglinenumber{4a}] \textit{Single-setting design:} if a control already makes $\mathcal{I}_c$ invertible ($X_\perp\neq0$ for $\vv$ and perturbative analysis), the setting can be used alone; may introduce incompatibility. \Comment{single-setting}
\item[\alglinenumber{4b}] \textit{Multi-setting design:} otherwise, combine at least $n_{\min}$ settings, until $\bigcap_c\ker\mathcal{I}_c=\{0\}$, ($X_\parallel\neq0$ for $\vv$ and perturbative analysis).  \Comment{multi-setting}
\setcounter{ALG@line}{4}
\State \textit{Optimize (optional):} Beyond the perturbative regime, choose $\epsilon_c$ and $\mu_c$ minimizing the Holevo Bound (see \cite{SM} Sec.~S2G).
\State \textit{Estimate and iterate:} measure each setting optimally, estimate $\hat{\boldsymbol\theta}$; set $\boldsymbol\theta_0\gets\hat{\boldsymbol\theta}$ and iterate the procedure up to convergence.
\Ensure Non-sloppy model $\varrho_{\mu}(\boldsymbol\theta)$, $\mathcal{I}_\mu(\boldsymbol\theta)$, $\mathcal{U}_\mu$
\end{algorithmic}
\vspace{2pt}\hrule height 0.8pt
\end{minipage}\par\vspace{6pt}
To demonstrate the validity of our protocol, we now apply the framework to a range of increasingly complex examples, from qubits to many-body quantum systems. 

\prlhead{Gap-Agnostic Quantum Thermometry} As a first paradigmatic example, we consider a qubit with energy gap $\Delta$ in thermal equilibrium at temperature $T$ ($k_B=1$), $\rho(\Delta,T)=e^{-H/T}/\mathcal{Z}$ with $H=\frac{\Delta}{2}(\mathbb{1}-\sigma_z)$ and $\mathcal{Z} = 1 + e^{-\Delta/T}$. In this setup, the QFIM coincides with the Fisher information of the populations, which depend on $\Delta$ and $T$ only through the ratio $\Delta/T$. As a result, with $w_1=1/\cosh^2(\Delta/2T)$,
\begin{equation}
  \label{eq:QFIM thermal qubit main}
  \mathcal{I}=\frac{w_1}{4T^4}\,\mathbf{u}\,\mathbf{u}^{\mathsf T},
  \qquad
  \mathbf{u}=\begin{pmatrix}T\\-\Delta\end{pmatrix},
\end{equation}
is singular with rank one, and the blind direction corresponds to the eigenvector $\vv_-\propto(\Delta, T)^{\mathsf T}$. No other choice of measure can remove sloppiness, as the QFIM bounds the classical Fisher information matrix. This condition is valid for any thermal state of a Hamiltonian $H=\Delta\,h$ with $h$ independent of the parameters $\Delta$ and $T$. 
According to Eq.\eqref{eq:perturbative main}, an additional probe with $X_\parallel\neq0$ is sufficient to remove sloppiness. A second realization with $\rho(\Delta+\epsilon,T)$ is again sloppy as $\mathcal{I}_{\epsilon}=w_2\,\mathbf{u}_\epsilon\mathbf{u}_\epsilon^{\mathsf T}/(4T^4)$, $\mathbf{u}_\epsilon=(T,-\Delta-\epsilon)^{\mathsf T}$ and $w_2=1/\cosh^2[(\Delta+\epsilon)/2T]$. Nevertheless, it is sensitive to a direction $\mathbf{u}_\epsilon$ rotated with respect to $\mathbf{u}$. The design $\mu$, $\varrho_{\mu}(\Delta,T)=\rho(\Delta,T)\otimes\rho(\Delta+\epsilon,T)$ then leads to $\mathcal{I}_{\mu} = \mathcal{I}+\mathcal{I}_{\epsilon}$, which is no longer sloppy, as $\det \mathcal{I}_{\mu} = \frac{w_1w_2\,\epsilon^2}{16\,T^6}$ is strictly positive for any $\epsilon\neq0$. Diagonalizing $\mathcal{I}_{\mu}$ we can obtain its smallest eigenvalue, $\lambda_{\mu,-}\simeq w_1\epsilon^2/[8T^2(\Delta^2+T^2)]$, which agrees with Eq.~\eqref{eq:perturbative main} (see \cite{SM} Sec.~S4A). Being the determinant different from zero, the QFIM is then invertible, and the quantum Cram\'er--Rao bounds on the joint estimation of $\Delta$ and $T$ from $M=N/2$ repetitions read
\begin{align}
  \label{eq:QCRB Delta composite thermal main}
  M\operatorname{Var}(\hat\Delta)
  &\geq\frac{4T^2}{\epsilon^2}\left[\frac{(\Delta+\epsilon)^2}{w_1}+\frac{\Delta^2}{w_2}\right], \\
  \label{eq:QCRB T composite thermal main}
  M\,\frac{\operatorname{Var}(\hat T)}{T^2}
  &\geq\frac{4T^2}{\epsilon^2}\left(\frac{1}{w_1}+\frac{1}{w_2}\right),
\end{align}
and diverge as $1/\epsilon^2$ in the sloppy limit $\epsilon\to0$. The bound expressed in Eqs.\eqref{eq:QCRB Delta composite thermal main} and \eqref{eq:QCRB T composite thermal main} can be reached with parameter-independent measurement of the population of the two probes.

Eq.~\eqref{eq:perturbative main} also unveils a different quantum resource: a known additional transverse term $(\epsilon/2)\,\sigma_x$ in the Hamiltonian provides $X_\perp\neq0$ and even a single-setting design is non-sloppy, with $\lambda_{\min}\simeq\epsilon^2\tanh^2(\Delta/2T)/[\Delta^2(\Delta^2+T^2)]$. For perturbations of equal norm, this exceeds the information of the two-setting gap shift by a factor $4\sinh^2(\Delta/2T)/(\Delta/2T)^2\geq4$, at the price of measuring the coherence of the probe and implementing collective measurements (see \cite{SM} Sec.~S4C). The two protocols are complementary: the single-setting design is preferable when the coherence can be measured, whereas the multi-setting design is the natural choice when only population measurements are accessible.

\prlhead{Self-Calibrating Coupling and Time Estimation} As a second example, we consider a unitary encoding $\rho(g,t)=e^{-itgH}\rho_0\,e^{itgH}$, where $g$ is a coupling and $t$ an interaction time ($\hbar=1$). Independently of the choice of the initial state $\rho_0$, the evolved state depends only on the accumulated phase $x=gt$. For a pure probe $|\psi_0\rangle$, $Q_x=4\left(\langle H^2\rangle-\langle H\rangle^2\right)$ \cite{liu2015quantum}, and the QFIM
\begin{equation}
  \label{eq:QFIM unitary main}
  \mathcal{I}=Q_x\,\mathbf{u}\,\mathbf{u}^{\mathsf T},
  \qquad
  \mathbf{u}=\begin{pmatrix}t\\g\end{pmatrix},
\end{equation}
is not full rank, and has null eigenvector $\vv_-\propto(-g,t)^{\mathsf T}$: any variation of $g$ and $t$ at fixed $gt$ leaves the state unchanged. No measurement or choice of initial state can discriminate the contribution of $g$ and $t$.

Again, according to Eq.\eqref{eq:perturbative main}, an additional probe $\rho(g+\epsilon,t)$, is also sloppy, with $\mathcal{I}_{\epsilon}=Q_x\,\mathbf{u}_\epsilon\mathbf{u}_\epsilon^{\mathsf T}$ and $\mathbf{u}_\epsilon=(t,g+\epsilon)^{\mathsf T}$, but its sensitive direction is rotated. The design for the self-calibration of coupling and time then reads $\varrho_{\mu}(g,t)=\rho(g,t)\otimes\rho(g+\epsilon,t)$, with QFIM $\mathcal{I}_{\mu}=\mathcal{I}+\mathcal{I}_{\epsilon}$, and is therefore not sloppy, since $\det \mathcal{I}_{\mu} =Q_x^2\,\epsilon^2t^2$, with $\mathcal{I}_{\mu}$ strictly positive for $\epsilon\neq0$, $t\neq0$ and $Q_x\neq0$, i.e.\ whenever $\left[ \rho_{0},H \right] \neq 0$. The known offset acts as a clock: the phase difference of the two probes, $\epsilon t$, does not depend on $g$ and fixes $t$, and the combination of the two models fixes $g$. The quantum Cram\'er--Rao bounds from $M=N/2$ repetitions read
\begin{align}
  \label{eq:QCRB g composite unitary main}
  M\operatorname{Var}(\hat g)&\geq\frac{g^2+(g+\epsilon)^2}{Q_x\,\epsilon^2t^2},\\
  \label{eq:QCRB t composite unitary main}
  M\operatorname{Var}(\hat t)&\geq\frac{2}{Q_x\,\epsilon^2} \, .
\end{align}
Both bounds diverge as $1/\epsilon^2$ in the sloppy limit $\epsilon\to0$, and they are attained by independent optimal phase measurements on the two probes. 

A known time offset, $\Tilde{\varrho}_{\mu}(g,t)=\rho(g,t)\otimes\rho(g,t+\tau)$, works analogously with $\det\Tilde{\mathcal{I}}_{\mu}=Q_x^2\tau^2g^2$, and provides the simplest implementation: the unitary evolution is repeated with a known additional time $\tau$. Thus, two probes with a known coupling offset provide a self-calibrating benchmark for estimating the coupling strength and duration of a unitary model. Alternatively, it is possible to remove sloppiness within a single-setting design, adding a known term  $\epsilon K$ to the Hamiltonian, as $\rho(g,t)=e^{-it(gH+\epsilon K)}\rho_0\,e^{it(gH+\epsilon K)}$, generally trading sloppiness for incompatibility (See \cite{SM} Sec.~S5).

\prlhead{Source Localization with a Sensor Network} As a third model, we consider an example in which the multi-settings design arises naturally: the quantum counterpart of the localization of a point-like source at $\mathbf{R}=r\ \hat{\mathbf{e}}_r(\theta,\phi)$ emitting an isotropic signal. A sensor in position $\mathbf{s}_j$ is affected only by its distance $d_j=|\mathbf{R}-\mathbf{s}_j|$ from the source, with QFI $Q_j$. Consequently, the quantum state of a sensor depends only on $d_j$, and not separately on the coordinates of the source $(r,  \theta, \phi)$. The QFIM of the coordinates of the signal source for any sensor has the form
\begin{equation}
  \label{eq:QFIM sensor main}
  \mathcal{I}^{(j)}=Q_j\,\mathbf{g}_j\mathbf{g}_j^{\mathsf T},
  \qquad
  \mathbf{g}_j=J^{\mathsf T}\hat{\mathbf{n}}_j,
\end{equation}
with $\hat{\mathbf{n}}_j=(\mathbf{R}-\mathbf{s}_j)/d_j$ and $J=\partial\mathbf{R}/\partial(r,\theta,\phi)$. The QFIM for a single sensor is therefore sloppy, as any variation in the source's position that leaves the sensor-source distance $d_j$ unchanged cannot be sensed, regardless of the measurement or local single-setting design. 

For a network of $N$ independent quantum sensors, $\mathcal{I}_{\mu}=\sum_jQ_j\,\mathbf{g}_j\mathbf{g}_j^{\mathsf T}$ has rank at most $N$, and thus obtaining a full-rank QFIM requires at least as many sensors as the source parameters. In the formalism of this letter, the sensor network provides a multi-setting design in which the different positions of the sensors intrinsically provide a $X_{\parallel}$ perturbation, as they are associated with different positions. For three sensors, $\det\mathcal{I}_{\mu}=Q_1Q_2Q_3\,r^4\sin^2\theta\,\big[\hat{\mathbf{n}}_1\cdot(\hat{\mathbf{n}}_2\times\hat{\mathbf{n}}_3)\big]^2$, which vanishes only for $\sin\theta=0$, a coordinate singularity of the polar axis, or for $\hat{\mathbf{n}}_1\cdot(\hat{\mathbf{n}}_2\times\hat{\mathbf{n}}_3)=0$, i.e., when the source lies in the plane of the sensors. Being the QFIM of a single sensor of rank one, its Uhlmann incompatibility is zero, and the multi-setting design composed of three sensors has $\mathcal{U}=0$. In principle, with three sensors, there is a residual mirror ambiguity with respect to the sensor plane that is invisible to the local QFIM and is removed by a fourth sensor (See \cite{SM} Sec.~S6). The same structure governs the localization of gravitational-wave sources, where two detectors confine the source to a ring on the sky, and three leave a mirror ambiguity with respect to the plane of the detectors~\cite{Fairhurst_2009}. 

\prlhead{Super-extensive Sloppiness Removal} We finally propose two many-body examples to show the effect of phase transitions and entanglement in our protocol (See \cite{SM} Sec.~S7). First, we consider the anisotropic XY chain in a transverse field, with periodic boundaries
\begin{equation}
    \label{eq:H XY field main}
    H=\sum_{j=1}^{N}\big[J_x\sigma^x_j\sigma^x_{j+1}+J_y\sigma^y_j\sigma^y_{j+1}\big] + h\sum_{j=1}^{N}\sigma^z_j,
\end{equation}
which is critical at $|h|=|J_x+J_y|$ \cite{zanardi2006ground, zanardi2007information}. Its ground state is a product of independent qubit-like states, one for each pair of momenta $(k,-k)$, with Bloch angles $\tan\theta_k=\Gamma_k/\varepsilon_k$, where $\varepsilon_k=2(J_x+J_y)\cos k+2h$ and $\Gamma_k=2(J_x-J_y)\sin k$. Hence, the QFIM is
\begin{equation}
  \label{eq:QFIM XY field main}
  \mathcal{I}=\sum_{k>0}\nabla\theta_k\,\nabla\theta_k^{\mathsf T},
\end{equation}
and, since each $\theta_k$ is invariant under $\boldsymbol\theta\to c\,\boldsymbol\theta$, with $\boldsymbol\theta=(J_x,J_y,h)$, $\mathcal{I}(\boldsymbol\theta)\boldsymbol\theta=0$, and the ground state only reveals ratios of the couplings. Considering a multi-setting design that alternates a probe with a magnetic field $h$ with a probe with magnetic field shifted by $\epsilon$, according to Eq.~\eqref{eq:perturbative main}, the information recovered along the formerly blind direction is $\lambda_{\min}\simeq\nu(1-\nu)\,\epsilon^2\mathcal{I}_{hh}/|\boldsymbol\theta|^2$, with $\mathcal{I}_{hh}$ the field susceptibility of the ground state. At the critical point $\mathcal{I}_{hh}\simeq N^2/[8(J_x-J_y)^2]$, so that $\lambda_{\min}$ grows as $N^2$, instead of $N$ away from criticality: quantum criticality makes the removal of sloppiness super-extensive. 

Second, we consider a dynamical GHZ probe, in which sloppiness is induced by an entangled probe rather than by the Hamiltonian. In this setup, $N$ spins ($N$ even) with periodic boundaries evolve for a time $t$, $|\psi_{\boldsymbol\theta}\rangle=e^{-iHt}|\psi_0\rangle$, under the Ising Hamiltonian
\begin{equation}
    \label{eq:H ZZ main}
    H=\theta_1\sum_{j=1}^{N}\sigma^z_j+\theta_2\Big(\sum_{j=1}^{N}\sigma^z_j+g\sum_{j=1}^{N}\sigma^z_j\sigma^z_{j+1}\Big).
\end{equation}
Since all terms commute, the QFIM is the $\boldsymbol\theta$-independent covariance matrix $\mathcal{I}_{ab}=4t^2\,\mathrm{Cov}_{\psi_0}(G_a,G_b)$ of the generators $G_1=M\equiv\sum_j\sigma^z_j$ and $G_2=M+gC$, with $C\equiv\sum_j\sigma^z_j\sigma^z_{j+1}$ \cite{liu2015quantum}. A product probe $|+\rangle^{\otimes N} = \left[ \nicefrac{\left( \ket{\downarrow} + \ket{\uparrow} \right)}{\sqrt{2}} \right]^{\otimes N} $ gives $\mathcal{I}_{|+\rangle^{\otimes N}}=4Nt^2\big(\begin{smallmatrix}1&1\\1& \zeta\end{smallmatrix}\big)$, with $\zeta=1+g^2$. For $g\ll1$, this state is associated with $\lambda_{\min}\simeq2g^2Nt^2$. The GHZ state $\ket{GHZ} = \nicefrac{(|{\uparrow\cdots\uparrow}\rangle+|{\downarrow\cdots\downarrow}\rangle)}{\sqrt2}$ gives instead $\mathcal{I}_{\ket{GHZ}}=4N^2t^2 \left(\begin{smallmatrix}1&1\\1&1\end{smallmatrix}\right)$, with Heisenberg scaling along $(1,1)$ but an exact blind direction $(1,-1)$ for every $N$ and $g$: the state depends only on $\theta_1+\theta_2$. Then, in this setup, a GHZ state trades a Heisenberg scaling for a sloppy configuration. As $\mathcal{I}_{\ket{GHZ}}$ is independent of $\boldsymbol\theta$, this direction does not rotate under a known shift, and shift-based designs leave $\lambda_{\min}=0$ at all orders in $\epsilon$. Our method still applies if the settings differ by the probe. Alternating, with weights $\nu$ and $1-\nu$, the GHZ and the cat state $ \ket{\chi} = \nicefrac{(|{\uparrow\uparrow\cdots\uparrow\uparrow}\rangle+|{\uparrow\downarrow\cdots\uparrow\downarrow}\rangle)}{\sqrt2}$, according to $\mathcal{I}_{\mu} = \nu \mathcal{I}_{\ket{GHZ}} + (1-\nu) \mathcal{I}_{\ket{\chi}}$ gives $\lambda_{\min}\simeq8\nu(1-\nu)\,g^2N^2t^2/(1+3\nu)$ for $g\ll1$. Hence, $\lambda_{\min}$ scales as $N^2$ rather than $N$ for product probes; as for quantum criticality, entanglement also makes the removal of sloppiness super-extensive.

\prlhead{Conclusions and outlook} 
In this Letter, we have characterized sloppiness in quantum statistical models in terms of blind directions in parameter space along which variations in parameters do not affect the quantum state. We have then developed a unified framework, summarized in an Algorithm, for removing sloppiness through external controls, and established a necessary and sufficient condition for restoring local parameter identifiability. Our framework unifies and extends existing strategies, providing a systematic approach to eliminate sloppiness across all quantum systems. We have further shown how coherent controls, criticality, and entangled probes can facilitate sloppiness removal. Natural extensions of our work include adaptive and randomized designs that relax the need for prior knowledge of the parameters.

\section*{End Matter}
We devote this End Matter to summarizing the scope and assumptions of our protocol for systematically eliminating sloppiness, which relies on a few key assumptions. (i) Controlled parameters $c$ must be associated with a property of the statistical model that can be modified in the experimental setup. (ii) When the control is associated with the shift of a parameter, such a shift $\epsilon$ must be known and precisely controllable. (iii) The protocol does not consider the effect of memory or correlations between different probe uses. Correlations can invalidate the additive QFIM formula. (iv) The QFIM is local, and ambiguities such as the $2\pi$ periodicity of a phase cannot be addressed. (v) The locality of the QFIM is also reflected in the sloppiness of the model, which may have parameter-dependent blind directions. (vi) Single- and multi-setting designs can be applied in ``parallel" across different probes or ``sequentially" re-initializing $\varrho_{\mu}(\boldsymbol{\theta})$. The two approaches yield the same results but correspond to different experimental setups and time durations. (vii) The protocol may introduce incompatibility, and different applications of the protocol may require parameter-dependent measurements. A broader discussion of the protocol's foundation and scope can be found in \cite{SM}, Sec.~S10.

Moreover, unlike similar classical computational experiments, in which a larger amount of data \cite{Apgar2010, Chachra_2011} was shown to be part of the origin of the gain, our results are structural. Repeating a fixed setting independently $M$ times multiplies its QFIM by $M$, while leaving its blind directions unchanged.

\begin{acknowledgments}
S.C. conceived the original idea, carried out the detailed calculations, and prepared the first draft of the paper. P.B. and M.G.A.P. contributed to the theoretical analysis and validation of the results. C.O. supervised the overall project. S.C. also recognizes several fruitful discussions with Chandan Kumar on sloppiness, multiparameter quantum metrology, and Gaussian states. This work was supported by the National Research Foundation of Korea (NRF) grants funded by the Korean government (MSIT) (No. RS-2024-00431768 and No. RS-2025-00515456), the Institute of Information \& Communications Technology Planning \& Evaluation (IITP) grants funded by the Korean government (MSIT) (No. IITP-2025-RS-2025-02283189, No. IITP-2025-RS-2025-02263264, and No. IITP-2025-RS-2025-25464990), and the Global Partnership Program of Leading Universities in Quantum Science and Technology (RS-2025-08542968) through the National Research Foundation of Korea (NRF) funded by the Korean government (MSIT).
\end{acknowledgments}

\prlhead{Data availability}
All data generated or analyzed during this study are included in the published article and its Supplemental Material.

\bibliography{references}

@misc{SM,
  note = {See Supplemental Material at [URL will be inserted by publisher] for
          the detailed calculations.}, 
          year={2026}
}

@article{Cavazzoni_2024, title={Characterization of partially accessible anisotropic spin chains in the presence of anti-symmetric exchange}, volume={26}, ISSN={1367-2630}, url={http://dx.doi.org/10.1088/1367-2630/ad48ae}, DOI={10.1088/1367-2630/ad48ae}, number={5}, journal={New Journal of Physics}, publisher={IOP Publishing}, author={Cavazzoni, Simone and Adani, Marco and Bordone, Paolo and Paris, Matteo G A}, year={2024}, month=May, pages={053024} }

@article{PARIS_2009, title={QUANTUM ESTIMATION FOR QUANTUM TECHNOLOGY}, volume={07}, ISSN={1793-6918}, url={http://dx.doi.org/10.1142/s0219749909004839}, DOI={10.1142/s0219749909004839}, number={supp01}, journal={International Journal of Quantum Information}, publisher={World Scientific Pub Co Pte Ltd}, author={PARIS, MATTEO G. A.}, year={2009}, month=Jan, pages={125–137} }

@article{Liu2020, title={Quantum Fisher information matrix and multiparameter estimation}, volume={53}, ISSN={1751-8121}, url={http://dx.doi.org/10.1088/1751-8121/ab5d4d}, DOI={10.1088/1751-8121/ab5d4d}, number={2}, journal={Journal of Physics A: Mathematical and Theoretical}, publisher={IOP Publishing}, author={Liu, Jing and Yuan, Haidong and Lu, Xiao-Ming and Wang, Xiaoguang}, year={2020}, month=Dec, pages={023001} }

@article{Albarelli2020, title={A perspective on multiparameter quantum metrology: From theoretical tools to applications in quantum imaging}, volume={384}, ISSN={0375-9601}, url={http://dx.doi.org/10.1016/j.physleta.2020.126311}, DOI={10.1016/j.physleta.2020.126311}, number={12}, journal={Physics Letters A}, publisher={Elsevier BV}, author={Albarelli, F. and Barbieri, M. and Genoni, M.G. and Gianani, I.}, year={2020}, month=Apr, pages={126311} }

@article{Braunstein1994, title={Statistical distance and the geometry of quantum states}, volume={72}, ISSN={0031-9007}, url={http://dx.doi.org/10.1103/physrevlett.72.3439}, DOI={10.1103/physrevlett.72.3439}, number={22}, journal={Physical Review Letters}, publisher={American Physical Society (APS)}, author={Braunstein, Samuel L. and Caves, Carlton M.}, year={1994}, month=May, pages={3439–3443} }

@book{Helstrom1976, author= {Helstrom, Carl W.}, title={Quantum Detection and Estimation Theory}, publisher={Academic Press}, address={New York}, year={1976} }

@article{Ragy2016, title={Compatibility in multiparameter quantum metrology}, volume={94}, ISSN={2469-9934}, url={http://dx.doi.org/10.1103/physreva.94.052108}, DOI={10.1103/physreva.94.052108}, number={5}, journal={Physical Review A}, publisher={American Physical Society (APS)}, author={Ragy, Sammy and Jarzyna, Marcin and Demkowicz-Dobrzański, Rafał}, year={2016}, month=Nov }

@book{Holevo2011,
  author    = {Holevo, Alexander S.},
  title     = {Probabilistic and Statistical Aspects of Quantum Theory},
  edition   = {2nd},
  publisher = {Edizioni della Normale},
  address   = {Pisa},
  year      = {2011}
}

@article{Carollo2019, title={On quantumness in multi-parameter quantum estimation}, volume={2019}, ISSN={1742-5468}, url={http://dx.doi.org/10.1088/1742-5468/ab3ccb}, DOI={10.1088/1742-5468/ab3ccb}, number={9}, journal={Journal of Statistical Mechanics: Theory and Experiment}, publisher={IOP Publishing}, author={Carollo, Angelo and Spagnolo, Bernardo and Dubkov, Alexander A and Valenti, Davide}, year={2019}, month={September}, pages={094010} }

@article{Giovannetti2011,
  author  = {Giovannetti, Vittorio and Lloyd, Seth and Maccone, Lorenzo},
  title   = {Advances in quantum metrology},
  journal = {Nat. Photonics},
  volume  = {5},
  pages   = {222},
  year    = {2011},
  doi     = {10.1038/nphoton.2011.35}
}

@article{Degen2017,
  author  = {Degen, C. L. and Reinhard, F. and Cappellaro, P.},
  title   = {Quantum sensing},
  journal = {Rev. Mod. Phys.},
  volume  = {89},
  pages   = {035002},
  year    = {2017},
  doi     = {10.1103/RevModPhys.89.035002}
}

@article{Gutenkunst2007,
  author  = {Gutenkunst, Ryan N. and Waterfall, Joshua J. and Casey, Fergal P. and Brown, Kevin S. and Myers, Christopher R. and Sethna, James P.},
  title   = {Universally sloppy parameter sensitivities in systems biology models},
  journal = {PLoS Comput. Biol.},
  volume  = {3},
  pages   = {e189},
  year    = {2007},
  doi     = {10.1371/journal.pcbi.0030189}
}

@article{Machta2013,
  author  = {Machta, Benjamin B. and Chachra, Ricky and Transtrum, Mark K. and Sethna, James P.},
  title   = {Parameter space compression underlies emergent theories and predictive models},
  journal = {Science},
  volume  = {342},
  pages   = {604},
  year    = {2013},
  doi     = {10.1126/science.1238723}
}

@article{Transtrum2015,
  author  = {Transtrum, Mark K. and Machta, Benjamin B. and Brown, Kevin S. and Daniels, Bryan C. and Myers, Christopher R. and Sethna, James P.},
  title   = {Perspective: Sloppiness and emergent theories in physics, biology, and beyond},
  journal = {J. Chem. Phys.},
  volume  = {143},
  pages   = {010901},
  year    = {2015},
  doi     = {10.1063/1.4923066}
}

@article{Yang2025, title={Overcoming Quantum Metrology Singularity through Sequential Measurements}, volume={135}, ISSN={1079-7114}, url={http://dx.doi.org/10.1103/gsyv-jllq}, DOI={10.1103/gsyv-jllq}, number={1}, journal={Physical Review Letters}, publisher={American Physical Society (APS)}, author={Yang, Yaoling and Montenegro, Victor and Bayat, Abolfazl}, year={2025}, month={June} }

@article{Mihailescu2026, title={Metrological symmetries in singular quantum multi-parameter estimation}, volume={11}, ISSN={2058-9565}, url={http://dx.doi.org/10.1088/2058-9565/ae1757}, DOI={10.1088/2058-9565/ae1757}, number={1}, journal={Quantum Science and Technology}, publisher={IOP Publishing}, author={Mihailescu, George and Sarkar, Saubhik and Bayat, Abolfazl and Campbell, Steve and Mitchell, Andrew K}, year={2026}, month=Nov, pages={015006} }

@article{Frigerio2025, title={Overcoming sloppiness for enhanced metrology in a Mach–Zehnder interferometer}, volume={24}, ISSN={1793-6918}, url={http://dx.doi.org/10.1142/s0219749925400015}, DOI={10.1142/s0219749925400015}, number={03}, journal={International Journal of Quantum Information}, publisher={World Scientific Pub Co Pte Ltd}, author={Frigerio, Massimo and Paris, Matteo G. A.}, year={2025}, month=Oct }

@article{Sharma2025, title={Mitigating sloppiness in joint estimation of successive squeezing parameters}, volume={27}, ISSN={1367-2630}, url={http://dx.doi.org/10.1088/1367-2630/ae1250}, DOI={10.1088/1367-2630/ae1250}, number={10}, journal={New Journal of Physics}, publisher={IOP Publishing}, author={Sharma, Priyanka and Olivares, Stefano and Mishra, Devendra Kumar and Paris, Matteo G A}, year={2025}, month=Oct, pages={104511} }

@article{He2025, title={Scrambling for precision: optimizing multiparameter qubit estimation in the face of sloppiness and incompatibility}, volume={58}, ISSN={1751-8121}, url={http://dx.doi.org/10.1088/1751-8121/adf585}, DOI={10.1088/1751-8121/adf585}, number={32}, journal={Journal of Physics A: Mathematical and Theoretical}, publisher={IOP Publishing}, author={He, Jiayu and Paris, Matteo G A}, year={2025}, month=Aug, pages={325301} }

@article{Apgar2010,
  author  = {Apgar, Joshua F. and Witmer, David K. and White, Forest M. and Tidor, Bruce},
  title   = {Sloppy models, parameter uncertainty, and the role of experimental design},
  journal = {Mol. BioSyst.},
  volume  = {6},
  pages   = {1890},
  year    = {2010},
  doi     = {10.1039/B918098B}
}

@book{Pukelsheim2006, title={Optimal Design of Experiments}, ISBN={9780898719109}, url={http://dx.doi.org/10.1137/1.9780898719109}, DOI={10.1137/1.9780898719109}, publisher={Society for Industrial and Applied Mathematics}, author={Pukelsheim, Friedrich}, year={2006}, month=Jan }

@article{Fairhurst_2009, title={Triangulation of gravitational wave sources with a network of detectors}, volume={11}, ISSN={1367-2630}, url={http://dx.doi.org/10.1088/1367-2630/11/12/123006}, DOI={10.1088/1367-2630/11/12/123006}, number={12}, journal={New Journal of Physics}, publisher={IOP Publishing}, author={Fairhurst, Stephen}, year={2009}, month=Dec, pages={123006} }

@article{Chachra_2011, title={Comment on “Sloppy models, parameter uncertainty, and the role of experimental design”}, volume={7}, ISSN={1742-206X}, url={http://dx.doi.org/10.1039/c1mb05046j}, DOI={10.1039/c1mb05046j}, number={8}, journal={Molecular BioSystems}, publisher={Oxford University Press (OUP)}, author={Chachra, Ricky and Transtrum, Mark K and Sethna, James P}, year={2011}, month=Apr, pages={2522–2522} }

@article{cavazzoni2026quantum,
  title={Quantum metrology of electric and magnetic dipole moments: ultimate limits and optimal regimes},
  author={Cavazzoni, Simone and Bordone, Paolo and Paris, Matteo GA},
  journal={arXiv preprint arXiv:2606.25510},
  year={2026}
}

@article{morris2022quantifying, title={Quantifying non-Markovian Memory in a Superconducting Quantum Computer}, volume={29}, ISSN={1793-7191}, url={http://dx.doi.org/10.1142/s123016122250007x}, DOI={10.1142/s123016122250007x}, number={02}, journal={Open Systems and Information Dynamics}, publisher={World Scientific Pub Co Pte Ltd}, author={Morris, Joshua and Pollock, Felix A. and Modi, Kavan}, year={2022}, month=Jun }

@article{zhong2013fisher,
  title={Fisher information under decoherence in Bloch representation},
  author={Zhong, Wei and Sun, Zhe and Ma, Jian and Wang, Xiaoguang and Nori, Franco},
  journal={Physical Review A—Atomic, Molecular, and Optical Physics},
  volume={87},
  number={2},
  pages={022337},
  year={2013},
  publisher={APS}
}

@article{chapeau2015optimized, title={Optimized probing states for qubit phase estimation with general quantum noise}, volume={91}, ISSN={1094-1622}, url={http://dx.doi.org/10.1103/physreva.91.052310}, DOI={10.1103/physreva.91.052310}, number={5}, journal={Physical Review A}, publisher={American Physical Society (APS)}, author={Chapeau-Blondeau, François}, year={2015}, month=May }

@article{alvarez2017quantum, title={Quantum information metric and Berry curvature from a Lagrangian approach}, volume={2017}, ISSN={1029-8479}, url={http://dx.doi.org/10.1007/jhep03(2017)044}, DOI={10.1007/jhep03(2017)044}, number={3}, journal={Journal of High Energy Physics}, publisher={Springer Science and Business Media LLC}, author={Alvarez-Jimenez, Javier and Dector, Aldo and Vergara, J. David}, year={2017}, month=Mar }

@article{zanardi2006ground, title={Ground state overlap and quantum phase transitions}, volume={74}, ISSN={1550-2376}, url={http://dx.doi.org/10.1103/physreve.74.031123}, DOI={10.1103/physreve.74.031123}, number={3}, journal={Physical Review E}, publisher={American Physical Society (APS)}, author={Zanardi, Paolo and Paunković, Nikola}, year={2006}, month=Sep }

@article{zanardi2007information, title={Information-Theoretic Differential Geometry of Quantum Phase Transitions}, volume={99}, ISSN={1079-7114}, url={http://dx.doi.org/10.1103/physrevlett.99.100603}, DOI={10.1103/physrevlett.99.100603}, number={10}, journal={Physical Review Letters}, publisher={American Physical Society (APS)}, author={Zanardi, Paolo and Giorda, Paolo and Cozzini, Marco}, year={2007}, month=Sep }

@article{giovannetti2006quantum,
  author  = {Giovannetti, Vittorio and Lloyd, Seth and Maccone, Lorenzo},
  title   = {Quantum Metrology},
  journal = {Phys. Rev. Lett.},
  volume  = {96},
  pages   = {010401},
  year    = {2006},
  doi     = {10.1103/PhysRevLett.96.010401}
}

@article{liu2015quantum, title={Quantum metrology with unitary parametrization processes}, volume={5}, ISSN={2045-2322}, url={http://dx.doi.org/10.1038/srep08565}, DOI={10.1038/srep08565}, number={1}, journal={Scientific Reports}, publisher={Springer Science and Business Media LLC}, author={Liu, Jing and Jing, Xiao-Xing and Wang, Xiaoguang}, year={2015}, month=Feb }

@article{ragazzi2024generalized, title={Generalized phase estimation in noisy quantum gates}, volume={110}, ISSN={2469-9934}, url={http://dx.doi.org/10.1103/physreva.110.052425}, DOI={10.1103/physreva.110.052425}, number={5}, journal={Physical Review A}, publisher={American Physical Society (APS)}, author={Ragazzi, Giovanni and Cavazzoni, Simone and Bordone, Paolo and Paris, Matteo G. A.}, year={2024}, month=Nov }

@article{tsang2020, title={Quantum Semiparametric Estimation}, volume={10}, ISSN={2160-3308}, url={http://dx.doi.org/10.1103/physrevx.10.031023}, DOI={10.1103/physrevx.10.031023}, number={3}, journal={Physical Review X}, publisher={American Physical Society (APS)}, author={Tsang, Mankei and Albarelli, Francesco and Datta, Animesh}, year={2020}, month=Jul }

\end{document}

\title{Supplemental Material for:\texorpdfstring{\\}{ }Systematic Elimination of Sloppiness in Quantum Metrology}

\author{Simone Cavazzoni}
\email{simone.cavazzoni@kaist.ac.kr}
\affiliation{Department of Physics, Korea Advanced Institute of Science and Technology, Daejeon 34141, Korea}

\date{\today}

\maketitle

\tableofcontents  

\newpage

\section{Theory of Quantum Estimation}
\label{sec:Theory of Quantum Estimation}

We begin this first section of the Supplementary Material with a review of quantum multiparameter estimation based on the definition of the quantum Fisher information matrix (QFIM) \cite{Liu2020, Albarelli2020}. This theory generalizes the concept of quantum Fisher information \cite{PARIS_2009}, setting the ultimate precision limit in the joint estimation of $p$ unknown parameters $\boldsymbol{\theta}=(\theta_1,\dots,\theta_p)$, with $\boldsymbol{\theta}\in\Theta\subseteq{\mathbb R}^p$, encoded in a quantum state $\rho(\boldsymbol{\theta})$ defined on a given Hilbert space $\mathscr{H}$. Throughout this work, we use \(\rho(\boldsymbol{\theta})\) and multiparameter quantum statistical model interchangeably.

\subsection{Quantum Fisher Information Matrix}

Since not all quantities are directly measurable in the quantum realm, estimation strategies must be employed to infer information about parameters that define the quantum statistical model. In particular, within the framework of quantum metrology, the true values of the parameters are inferred from measurement results and subsequent classical data processing. Any estimation strategy can be summarized as follows:
\begin{enumerate}[label=(\roman*)]
    \item perform a positive operator-valued measure (POVM), $\left\{\Pi_x\right\}$, with $x\in\mathcal{X}$, $\Pi_x \geq 0\, \forall x$, and $\sum_{x\in\mathcal{X}} \Pi_x = {\mathbb 1}$;
    \item process the data, according to an estimator, which is a map $\hat{\boldsymbol{\theta}}(\{x\})$, with components $\hat\theta_a(\{x\})$, from the measurement outcome space $\mathcal{X}\times \mathcal{X}\dots \times \mathcal{X}$ ($M$ times) to the domain $\Theta$, where $M$ denotes the number of repeated measurements.
\end{enumerate}
For unbiased estimators \footnote{An estimator is said to be unbiased if $\sum_{\{x\}} p(\{x\}|\boldsymbol{\theta})\, \hat\theta_a(\{x\}) = \theta_a$ for every $a$ and every $\boldsymbol{\theta}\in\Theta$, where $p(\{x\}|\boldsymbol{\theta})=\prod_{i=1}^{M}p(x_i|\boldsymbol{\theta})$}, the ultimate precision related to the joint estimation of the $p$ parameters is set by the matrix form of the Cram\'er--Rao theorem, 
\begin{equation}
    \label{eq:CRB multi supp}
    \operatorname{Cov}(\hat{\boldsymbol{\theta}}) \geq \frac{1}{M}\, \mathcal{F}(\boldsymbol{\theta})^{-1} \, ,
\end{equation}
where $\operatorname{Cov}(\hat{\boldsymbol{\theta}})$ is the covariance matrix of the parameters and $\mathcal{F}(\boldsymbol{\theta})$ is the classical Fisher information matrix (FIM), with elements
\begin{equation}
    \label{eq:FIM multi supp}
    \mathcal{F}_{ab}(\boldsymbol{\theta}) = \sum_{x} \frac{\partial_a p(x|\boldsymbol{\theta})\, \partial_b p(x|\boldsymbol{\theta})}{p(x|\boldsymbol{\theta})} \, ,
\end{equation}
with $\partial_a\equiv\partial/\partial\theta_a$. Here $p(x|\boldsymbol{\theta})$ is the conditional probability of obtaining the outcome $x$ when the parameters assume the value $\boldsymbol{\theta}$. According to the postulates of quantum mechanics, $p(x|\boldsymbol{\theta})$ is related to the results of a measurement according to Born's rule $p(x|\boldsymbol{\theta}) = \Tr\left[\rho(\boldsymbol{\theta})\, \Pi_x\right]$. The diagonal elements $\mathcal{F}_{aa}$ are the Fisher information of a single parameter $\theta_{a}$, while the non-diagonal elements are related to the correlations between the different parameters. 

The bound in Eq.\eqref{eq:CRB multi supp} requires $\mathcal{F}(\boldsymbol{\theta})$ to be invertible: if $\mathcal{F}(\boldsymbol{\theta})$ is singular (i.e., it has at least one zero eigenvalue), a multiparameter estimation procedure cannot be performed with respect to all the $p$ parameters of the system. Instead of working with matrix bounds, it is often convenient to introduce a scalar figure of merit through a positive weight matrix $W$, transforming Eq.\eqref{eq:CRB multi supp} into
\begin{equation}
    \label{eq:weighted CRB multi supp}
    \Tr\left[W \operatorname{Cov}(\hat{\boldsymbol{\theta}})\right]
    \geq \frac{1}{M}\,\Tr\left[W \mathcal{F}(\boldsymbol{\theta})^{-1}\right] \, .
\end{equation}
The simplest choice is $W={\mathbb 1}$, for which the left-hand side is the sum of the mean square errors of all estimators. The relations in Eqs.\eqref{eq:CRB multi supp}-\eqref{eq:weighted CRB multi supp} depend on the choice of the POVM. 

To obtain a measurement-independent bound, we have to introduce the quantum counterpart of the FIM, i.e., the quantum Fisher information matrix (QFIM). To define the QFIM, we first have to introduce for each parameter $\theta_a$, the symmetric logarithmic derivative (SLD) $\mathcal{L}_a$, i.e., the self-adjoint operator solving the Lyapunov equation
\begin{equation}
    \label{eq:SLD multi supp}
    2\, \partial_a \rho(\boldsymbol{\theta}) = \{\mathcal{L}_a,\rho(\boldsymbol{\theta})\} \, .
\end{equation}
The spectral measurement of each SLD $\mathcal{L}_a$ gives the optimal POVM that maximizes the Fisher information for each parameter $\theta_a$. Based on the definition of the SLDs, we can define the QFIM as 
\begin{equation}
    \label{eq:QFIM multi supp}
    \mathcal{I}_{ab}(\boldsymbol{\theta}) \equiv
    \frac{1}{2}\Tr\left[\rho(\boldsymbol{\theta})\{\mathcal{L}_a,\mathcal{L}_b\}\right]
    = \Re{\Tr\left[\rho(\boldsymbol{\theta})\,\mathcal{L}_a\mathcal{L}_b\right]} \, ,
\end{equation}
whose diagonal elements $\mathcal{I}_{aa}=\Tr\left[\rho(\boldsymbol{\theta})\,\mathcal{L}_a^2\right]$ are the single-parameter QFIs. By construction, each diagonal element of the QFIM is greater than or equal to the corresponding element in the FIM, and it can be seen as the amount of information about the parameters $\theta_{a}$ that the quantum system $\rho(\boldsymbol{\theta})$ carries. The off-diagonal elements of the QFIM quantify the correlations among the parameters, which always reduce the attainable precision, as 
\begin{equation}
    \label{eq:correlations multi supp}
    \big[\mathcal{I}(\boldsymbol{\theta})^{-1}\big]_{aa} \geq \frac{1}{\mathcal{I}_{aa}(\boldsymbol{\theta})} \, ,
\end{equation}
with equality if and only if $\mathcal{I}_{ab}=0$ for all $b\neq a$. Hence, estimating $\theta_a$ jointly with the other parameters is never more precise than estimating it when the others are known. Since the elements of the QFIM are defined through the SLDs, the QFIM provides only an upper bound to the FIM for any POVM \cite{Liu2020}, 
\begin{equation}
    \label{eq:FIM bound multi supp}
    \mathcal{F}(\boldsymbol{\theta}) \leq \mathcal{I}(\boldsymbol{\theta}) \qquad \forall\,\{\Pi_x\} \, ,
\end{equation}
which leads to the multiparameter quantum Cram\'er--Rao bound (QCRB) \cite{Helstrom1976}
\begin{equation}
    \label{eq:QCRB multi supp}
    \operatorname{Cov}(\hat{\boldsymbol{\theta}}) \geq \frac{1}{M}\,\mathcal{F}(\boldsymbol{\theta})^{-1} \geq \frac{1}{M}\,\mathcal{I}(\boldsymbol{\theta})^{-1} \, ,
    \qquad
    \Tr\left[W \operatorname{Cov}(\hat{\boldsymbol{\theta}})\right]
    \geq \frac{1}{M}\,\Tr\left[W \mathcal{F}(\boldsymbol{\theta})^{-1}\right] \geq \frac{1}{M}\,\Tr\left[W \mathcal{I}(\boldsymbol{\theta})^{-1}\right] \, .
\end{equation}
The single-parameter quantum metrology is a special case of this theory in which only one parameter is unknown, i.e. $\boldsymbol{\theta}\in\Theta\subseteq{\mathbb R}^p$ with $p=1$. As for its classical counterpart, Eq.\eqref{eq:QCRB multi supp} also requires the QFIM to be non-singular, and Eq.\eqref{eq:FIM bound multi supp} intrinsically states that if the QFIM is singular, then every FIM is as well. 

In addition to the definition of the (Q)FIM and the precision bounds, quantum estimation also requires the explicit definition of the SLDs. For pure states $\rho(\boldsymbol{\theta})=|\psi(\boldsymbol{\theta})\rangle\langle\psi(\boldsymbol{\theta})|$ the SLDs are
\begin{equation}
    \label{eq:SLD pure state multi supp}
    \mathcal{L}_a = 2\left( \ket{\partial_a \psi(\boldsymbol{\theta})} \bra{\psi(\boldsymbol{\theta})}
    + \ket{\psi(\boldsymbol{\theta})} \bra{\partial_a \psi(\boldsymbol{\theta})} \right) \, ,
\end{equation}
and the QFIM may be rewritten as
\begin{equation}
    \label{eq:QFIM pure states multi supp}
    \mathcal{I}^{\psi}_{ab} (\boldsymbol{\theta}) = 4\,\Re\big[\braket{\partial_a \psi}{\partial_b \psi}
    - \braket{\partial_a \psi}{\psi}\braket{\psi}{\partial_b \psi}\big] \, .
\end{equation}
The explicit expression of the SLDs for a general non-pure state can be derived from the Lyapunov equation. Writing $\rho(\boldsymbol{\theta})$ in its eigenbasis, $\rho(\boldsymbol{\theta}) = \sum_{n} \rho_n | \lambda_n \rangle \langle \lambda_n|$, we can write
\begin{equation}
    \label{eq:SLD e-basis multi supp}
    \mathcal{L}^{\rho}_a = 2 \sum_{nm}
    \frac{\langle \lambda_m | \partial_a \rho(\boldsymbol{\theta})|\lambda_n \rangle}{\rho_n + \rho_m}
    | \lambda_m \rangle \langle \lambda_n | \, ,
\end{equation}
where the sum includes only terms with $\rho_n + \rho_m \neq 0$, and both the eigenvalues $\rho_n$ and the eigenvectors $|\lambda_n\rangle$ may depend on $\boldsymbol{\theta}$. Using Eq.\eqref{eq:SLD e-basis multi supp}, the QFIM can be rewritten as
\begin{equation}
    \label{eq:QFIM e-basis multi supp}
    \mathcal{I}^{\rho}_{ab}(\boldsymbol{\theta}) = 2 \sum_{nm}
    \frac{\Re{\langle \lambda_m | \partial_a \rho(\boldsymbol{\theta})|\lambda_n \rangle
    \langle \lambda_n | \partial_b \rho(\boldsymbol{\theta})|\lambda_m \rangle}}{\rho_n + \rho_m} \, .
\end{equation}
Separating the contributions of the eigenvalues and of the eigenvectors, with the same restriction on the sums, it becomes
\begin{equation}
    \label{eq:QFIM classical quantum multi supp}
    \mathcal{I}^{\rho}_{ab}(\boldsymbol{\theta}) =
    \sum_{n} \frac{\partial_a \rho_n\, \partial_b \rho_n}{\rho_n}
    + 2\sum_{n\neq m} \frac{(\rho_n-\rho_m)^2}{\rho_n+\rho_m}
    \Re{\langle \lambda_n | \partial_a \lambda_m \rangle
    \langle \partial_b \lambda_m | \lambda_n \rangle} \, .
\end{equation}
The first term is the classical FIM of the distribution $\{\rho_n\}$, while the second one accounts for the dependence of the eigenvectors on the parameters. When the eigenbasis
does not depend on $\boldsymbol{\theta}$, only the first term survives, and the QFIM coincides with the FIM of a measurement in the eigenbasis of $\rho(\boldsymbol{\theta})$. 

Under a change of parameters $\boldsymbol{\theta}=\boldsymbol{\theta}(\boldsymbol{\xi})$ the QFIM transforms as a metric tensor, $\mathcal{I}(\boldsymbol{\xi})=J^{\mathsf T}\,\mathcal{I}(\boldsymbol{\theta})\,J$, with $J_{ab}=\partial\theta_a/\partial\xi_b$ the Jacobian matrix. In particular, if the state depends on $\boldsymbol{\theta}$ only through a single function $x(\boldsymbol{\theta})$, then
\begin{equation}
    \label{eq:rank one QFIM multi supp}
    \mathcal{I}_{ab}(\boldsymbol{\theta}) = Q_x\, \partial_a x\, \partial_b x \qquad Q_{x} > 0 \, \, ,
\end{equation}
where $Q_x$ is the scalar QFI for the parameter $x$. Such a QFIM has rank one: its only non-zero eigenvalue is $Q_x\,|\nabla x|^2$, with eigenvector $\nabla x/|\nabla x|$ ($\nabla x \neq 0$), and the model is sloppy along all the directions $\mathbf{v}$ with $\mathbf{v}\cdot\nabla x=0$, i.e. those that leave $x$ unchanged. This is the case of the thermal and unitary models considered in this work, where $x=\Delta/T$ and $x=gt$, respectively (the detailed discussion is present in the Main text and in the following sections of this supplementary material). In general, unlike single-parameter quantum metrology, quantum multiparameter estimation must also account for possible non-commutativity of optimal measurements, as the QCRB may not be saturated due to incompatibility among the SLDs. Specifically, the bound of Eq.\eqref{eq:QCRB multi supp} can be saturated by a single measurement if the SLDs commute $[\mathcal{L}_a,\mathcal{L}_b]=0$, by measuring in their common eigenbasis. More generally, it is asymptotically attainable, with collective measurements on many copies of the state, if and only if the weak commutativity condition,
\begin{equation}
    \label{eq:compatibility multi supp}
    \Tr\left[\rho(\boldsymbol{\theta})\,[\mathcal{L}_a,\mathcal{L}_b]\right] = 0
    \qquad \forall\, a,b
\end{equation}
holds \cite{Ragy2016}. Otherwise, the ultimate attainable bound is the Holevo Cram\'er--Rao bound, which lies between $\Tr[W\mathcal{I}^{-1}]/M$ and twice this value \cite{Holevo2011, Carollo2019}.

\subsection{Uhlmann matrix} 

To account for the incompatibility of the different optimal measurements associated with each parameter $\theta_a$, we have to introduce the Uhlmann matrix $\mathcal{U}$. While QFIM sets the precision through the quantum Cramér-Rao bound, its attainability is governed by the antisymmetric counterpart of Eq.\eqref{eq:QFIM multi supp}, which intrinsically defines $\mathcal{U}(\boldsymbol{\theta})$:
\begin{equation}
    \label{eq:Uhlmann multi supp}
    \mathcal{U}_{ab}(\boldsymbol{\theta}) \equiv
    \frac{1}{2i}\Tr\left[\rho(\boldsymbol{\theta})\,[\mathcal{L}_a,\mathcal{L}_b]\right]
    = \Im{\Tr\left[\rho(\boldsymbol{\theta})\,\mathcal{L}_a\mathcal{L}_b\right]} \, ,
    \qquad
    \Tr\left[\rho(\boldsymbol{\theta})\,\mathcal{L}_a\mathcal{L}_b\right]
    = \mathcal{I}_{ab}(\boldsymbol{\theta}) + i\,\mathcal{U}_{ab}(\boldsymbol{\theta}) \, .
\end{equation}
Also known as the mean Uhlmann curvature \cite{Carollo2019}, $\mathcal{U}(\boldsymbol{\theta})$ is, by definition, a real antisymmetric $p\times p$ matrix. The weak commutativity condition of Eq.\eqref{eq:compatibility multi supp} reads $\mathcal{U}(\boldsymbol{\theta})=0$; otherwise, $\mathcal{U}(\boldsymbol{\theta})$ bounds the distance between the QCRB and the Holevo bound $C_{\rm H}$, i.e.  the minimum of $M\Tr[W\operatorname{Cov}(\hat{\boldsymbol{\theta}})]$ that can be achieved asymptotically with collective measurements \cite{Carollo2019, Albarelli2020},
\begin{equation}
    \label{eq:Holevo multi supp}
    \Tr\left[W\mathcal{I}(\boldsymbol{\theta})^{-1}\right] \leq C_{\rm H}
    \leq \Tr\left[W\mathcal{I}(\boldsymbol{\theta})^{-1}\right]
    + \left\|\sqrt{W}\,\mathcal{I}(\boldsymbol{\theta})^{-1}\mathcal{U}\,\mathcal{I}(\boldsymbol{\theta})^{-1}\sqrt{W}\right\|_1
    \leq \left(1+\mathcal{R}\right)\Tr\left[W\mathcal{I}(\boldsymbol{\theta})^{-1}\right] \, ,
\end{equation}
where $\|\cdot\|_1$ is the trace norm and $\mathcal{R}$ is the largest modulus of the eigenvalues of $i\,\mathcal{I}(\boldsymbol{\theta})^{-1}\mathcal{U}(\boldsymbol{\theta})$. $\mathcal{R}$, with $0\leq\mathcal{R}\leq1$, gives the factor of two quoted above, and quantifies the incompatibility of the model independently of the weight matrix \cite{Carollo2019}. For pure states, Eq.\eqref{eq:SLD pure state multi supp} combined with Eq.\eqref{eq:Uhlmann multi supp} gives
\begin{equation}
    \label{eq:Uhlmann pure states multi supp}
    \mathcal{U}^{\psi}_{ab}(\boldsymbol{\theta}) = 4\,\Im{\braket{\partial_a \psi}{\partial_b \psi}} \, ,
\end{equation}
so that $\mathcal{I}^{\psi}(\boldsymbol{\theta})=4\,\Re\,\mathcal{Q}$ and $\mathcal{U}^{\psi}(\boldsymbol{\theta})=4\,\Im\,\mathcal{Q}$, with $\mathcal{Q}_{ab}=\braket{\partial_a \psi}{\partial_b \psi}-\braket{\partial_a \psi}{\psi}\braket{\psi}{\partial_b \psi}$. For mixed states Eq.\eqref{eq:SLD e-basis multi supp} gives, with the same restriction on the sums as in
Eq.\eqref{eq:QFIM e-basis multi supp},
\begin{equation}
    \label{eq:Uhlmann e-basis multi supp}
    \mathcal{U}^{\rho}_{ab}(\boldsymbol{\theta}) = 2 \sum_{nm}
    \frac{\rho_m-\rho_n}{(\rho_n + \rho_m)^2}\,
    \Im{\langle \lambda_m | \partial_a \rho(\boldsymbol{\theta})|\lambda_n \rangle
    \langle \lambda_n | \partial_b \rho(\boldsymbol{\theta})|\lambda_m \rangle} \, .
\end{equation}

\section{General framework for sloppiness removal}
\label{sec:framework}

After a brief recap of the theory of multiparameter quantum estimation, we formalize the framework outlined in the main text. We first characterize sloppiness in the Bures metric and then introduce a general method to remove any singularity of the QFIM. Then we quantify the required resources and explain how to optimize the method. We also analyze the method's compatibility and finally classify the existing strategies within the framework. Additionally, for simplicity of notation, from now on we may omit the dependence on $\boldsymbol{\theta}$ in the (Q)FIM, Uhlmann matrix or in the statistical model.

\subsection{Sloppiness in Bures Metric}
\label{sec:symmetry}

Being defined only through the quantum state $\rho(\boldsymbol{\theta})$ and its derivative $\partial_{a} \rho(\boldsymbol{\theta})$, the QFIM is an intrinsic property of the quantum statistical model and can be directly related to the Bures metric \cite{Braunstein1994}. Mathematically, according to the definition of the metric, we have that 
\begin{equation}
    \label{eq:Bures Metric}
    ds_B^2(\rho_\theta,\rho_{\theta+d\theta}) = \frac{1}{4}\sum_{ab}\mathcal{I}_{ab}\,d\theta_a\,d\theta_b \, .
\end{equation}
The eigenvectors of $\mathcal{I}(\boldsymbol{\theta})$ identify the combinations of parameters to which the state is most (largest eigenvalue) and least (smallest eigenvalue) sensitive. In particular, a singular QFIM, $\det\mathcal{I}(\boldsymbol{\theta})=0$, defines a sloppy model: there exist some vectors $\mathbf{v}$ for which Eq.\eqref{eq:FIM bound multi supp} gives $0\leq\mathbf{v}^{\mathsf T}\mathcal{F}\mathbf{v}\leq\mathbf{v}^{\mathsf T}\mathcal{I}\mathbf{v}=0$ for every POVM, so that no measurement can estimate the combination of parameters along $\mathbf{v}$. The kernel, defined by the normalized eigenvectors associated with null eigenvalues of the QFIM, identifies the directions in parameter space along which the quantum state carries no locally accessible information, corresponding to locally unidentifiable parameter combinations. The Uhlmann matrix vanishes along these directions: if $\mathcal{I}\mathbf{v}=0$, then $\mathbf{v}^{\mathsf T}(\mathcal{I}+i\,\mathcal{U})\mathbf{v}=0$, as $\mathbf{v}^{\mathsf T}\mathcal{U}\mathbf{v}=0$ by antisymmetry. Compared with incompatibility, sloppiness is the main limitation of multiparameter metrology, as it completely prevents the application of any multiparameter estimation protocol over all the $p$ parameters. Thus, developing a general strategy to eliminate sloppiness in quantum statistical models is a key step toward advancing multiparameter quantum metrology. Let $\rho(\boldsymbol\theta)$, with $\boldsymbol\theta\in\Theta\subseteq\mathbb{R}^p$, be a quantum statistical model of constant rank with symmetric logarithmic derivatives $\mathcal{L}_a$ and QFIM $\mathcal{I}(\boldsymbol\theta)$. For a direction $\mathbf{v}\in\mathbb{R}^p$, the derivative $\partial_{\mathbf v}\rho=\sum_av_a\partial_a\rho$ has SLD $\mathcal{L}_{\mathbf v}=\sum_av_a\mathcal{L}_a$, and
\begin{equation}
  \label{eq:vFv}
  \mathbf{v}^{\mathsf T}\mathcal{I}\mathbf{v}=\Tr\big(\rho\,\mathcal{L}_{\mathbf v}^2\big) \, .
\end{equation} 
Hence $\mathcal{I}\mathbf{v}=0$ if and only if $\mathcal{L}_{\mathbf v}\rho^{1/2}=0$, i.e. if and only if $\partial_{\mathbf v}\rho=\frac12\{\rho,\mathcal{L}_{\mathbf v}\}=0$: the kernel of $\mathcal{I}$ contains exactly the directions along which the state does not change, which we call blind directions. In the Bures distance, this means that the infinitesimal distance between two states, given by the variation of parameters along $\mathbf{v}$, is zero, which implies $ds_B^2=0$; the quantum statistical model does not contain information about the parameters that define the direction $\mathbf{v}$. The spectral decomposition of the Bures metric can be written as
\begin{equation}
    \label{eq:bures metric diagonal}
    g^B = \frac{1}{4}\mathcal{I} = \frac{1}{4} \sum_{k}\lambda_k\,\mathbf{v}_k\mathbf{v}_k^{T}, 
\end{equation}
with $\lambda_k\ge 0$ and $\{\mathbf{v}_k\}$ an orthonormal basis of the parameter space. Writing $d\theta=\sum_k d\xi_k\,\mathbf{v}_k$, with $d\xi_k=\mathbf{v}_k\cdot d\theta$, the line element becomes diagonal,
\begin{equation}
  ds_B^2=\frac{1}{4}\sum_{k}\lambda_k\,d\xi_k^2 \, ,
  \label{eq:line_element}
\end{equation}
so that each eigenvalue sets the rate at which the state moves away, in Bures distance, along the corresponding eigenvector. This explains the origin of sloppiness: for any $\mathbf{u}\in\ker \mathcal{I}=\operatorname{span}\{\mathbf{v}_k:\lambda_k=0\}$ one has $g^B(\mathbf{u},\mathbf{w})=\frac{1}{4}\,\mathbf{w}^{T} \mathcal{I} \mathbf{u}=0$ for every $\mathbf{w}$: the Bures metric vanishes identically. Then, the state $\rho(\boldsymbol{\theta})$ does not depend on $p$ parameters, but rather on some $q$ ``effective" parameters with $q<p$, that are combinations of the initial elements of $\boldsymbol{\theta}$. 

In practice, many parameter encodings can lead to sloppiness, but some are more common than others. As anticipated in the Main Text, some common sources of sloppiness are multiplicative or additive encodings. For multiplicative encodings, the effective parameters are products or ratios of the original ones, as for $\Delta/T$ in thermal states, for the phase $gt$ of a unitary encoding (see the examples in the Main Text). For additive encodings, the effective parameters are linear combinations of the original parameters, as in the application of different phases in series. Other practical examples of sloppiness can be found in sensors that respond only to their distance from a source, whose blind directions generate the rotations of the source about the sensor (Sec. \ref{sec:localization}). Generally, different models yield different effective parameters, and to remove sloppiness, it is necessary to conduct a systematic study of the resources and methodologies required. All these encodings are special cases of a general structure, which is conveniently described by the Jacobian map from the original to the effective parameters.

Consider now a state that depend on $\boldsymbol\theta$ only through $q<p$ effective parameters as $\mathbf{x}=\mathbf{f}(\boldsymbol\theta)\in\mathbb{R}^q$. In this condition, the statistical model is entirely defined by \ $\rho(\boldsymbol\theta)=\bar\rho\big(\mathbf{f}(\boldsymbol\theta)\big)=\bar\rho(\mathbf{x})$, where $\bar\rho(\mathbf{x})$ is a model with SLDs $\bar{\mathcal{L}}_\alpha$ and QFIM $\bar{\mathcal{I}}(\mathbf{x})$. Consider now $ J _{\alpha a}=\partial f_\alpha/\partial\theta_a$, i.e. the $q\times p$ Jacobian; by the chain rule, $\partial_a\rho=\sum_\alpha J _{\alpha a}\,\partial\bar\rho/\partial x_\alpha$ and, since the SLD equation is linear, $\mathcal{L}_a=\sum_\alpha J _{\alpha a}\bar{\mathcal{L}}_\alpha$, we have
\begin{equation}
  \label{eq:QFIM_jacobian}
  \mathcal{I}(\boldsymbol\theta)= J ^{\mathsf T}(\boldsymbol\theta)\,\bar{\mathcal{I}}\big(\mathbf{f}(\boldsymbol\theta)\big)\, J (\boldsymbol\theta)\,.
\end{equation}
Hence $\operatorname{rank}\mathcal{I}\le\operatorname{rank} J \le q<p$: the model has at least $p-q$ blind directions at every point, which correspond to the orthogonal vectors to all gradients $\nabla f_\alpha$. Analogously, the blind directions are the tangent vectors to $\{\boldsymbol\theta:\mathbf{f}(\boldsymbol\theta)=\mathbf{x}\}$, whose points practically correspond to states that cannot be distinguished \cite{Mihailescu2026}. For the effective model $\bar{\mathcal{I}}(\mathbf{x})$ the line element becomes
\begin{equation}
  \label{eq:line_element_eff}
  ds_B^2=\frac{1}{4}\sum_{\alpha\beta}\bar{\mathcal{I}}_{\alpha\beta}(\mathbf{x})\,dx_\alpha\,dx_\beta\,,
\end{equation}
and does not depend on the blind directions. 

The method proposed in this paper basically consists in completing $\mathbf{x}$ with $p-q$ functions $\mathbf{y}(\boldsymbol\theta)$ such that the statistical model associated with $\boldsymbol\theta\mapsto(\mathbf{x},\mathbf{y})$ is locally invertible. When the elements of $ J $ are fully known, one can take as $\mathbf{y}$ any $p-q$ combinations of the original parameters for which the remaining $q$ columns of $ J $ are linearly independent. For additive encodings, $\mathbf{f}(\boldsymbol\theta)=A\boldsymbol\theta$ with $A$ a constant $q\times p$ matrix, such as $x=\mathbf{a}\cdot\boldsymbol\theta$ for phases in series \cite{Frigerio2025}, the Jacobian $ J =A$ is constant. Complementarily, for multiplicative encodings, $x_\alpha=\prod_a\theta_a^{\gamma_{\alpha a}}$ with $\theta_a>0$, such as $\Delta/T$ for gap-agnostic quantum thermometry (Sec.\ref{sec:AQT}) or $gt$ for the self-calibrating coupling and time (Sec.\ref{sec:S-CQCaTE}), the Jacobian $ J _{\alpha a}=\gamma_{\alpha a}x_\alpha/\theta_a$ depends on the point. However, the change of coordinates $\eta_a=\ln\theta_a$ maps the model onto an additive one, $\ln x_\alpha=\sum_a\gamma_{\alpha a}\eta_a$, whose blind directions $\mathbf{u}\in\ker\boldsymbol\gamma$, with $\boldsymbol\gamma$ the matrix of the exponents, are constant. Transforming back with $\partial\boldsymbol\theta/\partial\boldsymbol\eta=\operatorname{diag}(\theta_1,\dots,\theta_p)$ gives
\begin{equation}
  \label{eq:blind_multiplicative}
  \mathbf{v}=\operatorname{diag}(\theta_1,\dots,\theta_p)\,\mathbf{u}\,,
\end{equation}
i.e.\ $\mathbf{v}=(\theta_1,-\theta_2)$ for $\theta_1\theta_2$ and $\mathbf{v}=(\theta_1,\theta_2)$ for $\theta_1/\theta_2$. As we will see in the following sections, the logarithmic map also connects the controls that remove sloppiness: the rescaling $\theta_a\to\kappa\theta_a$ for additive symmetries becomes the shift $\eta_a\to\eta_a+\ln\kappa$, whereas the shift $\theta_a\to\theta_a+c$ becomes the non-linear map $\eta_a\to\ln(e^{\eta_a}+c)$, the opposite holds for multiplicative models.

Since Eq.~\eqref{eq:QFIM_jacobian} holds for any differentiable dependence, more complicated encodings only require the computation of the Jacobian $ J $. For a generic $\mathbf{f}$, the blind directions change from point to point and the coordinates $(\mathbf{x},\mathbf{y})$ exist, in general, only locally. Nevertheless, since they always exist, every sloppy model is locally equivalent to an additive one up to a Jacobian of coordinate exchange. The real difference between models lies in how the control is implemented, as we will explicitly illustrate in the following Sections (see for example Sec.\ref{sec:AQT} and Sec.\ref{sec:localization}).

\subsection{Controlled Models and Designs}
\label{sec:designs}

Since sloppiness is a property of $\rho(\boldsymbol\theta)$, its removal requires a modification of the statistical model itself. Indeed, to remove sloppiness we consider a known control $c\in\mathcal{C}$, obtaining a family $\rho_c(\boldsymbol\theta)$ with QFI matrices $\mathcal{I}_c(\boldsymbol\theta)$. The control may act on the parameters in several different ways: as for a known shift or rescaling of a parameter, or on the encoding, as for an additional term in the Hamiltonian, a scrambling unitary between two encoding stages, an input state, an ancilla or a phase reference, an interrogation time, or the position of a sensor. A design $\mu$ over a finite set of controls assigns a fraction $\mu_c$ of the $N$ probe uses to the setting so that the global state is $\varrho_\mu(\boldsymbol\theta)=\bigotimes_c\rho_c(\boldsymbol\theta)^{\otimes\mu_cN}$. Since the QFIM is additive over independent uses, the QFIM per probe use reads
\begin{equation}
  \label{eq:design QFIM}
  \mathcal{I}_\mu(\boldsymbol\theta)=\sum_c\mu_c\,\mathcal{I}_c(\boldsymbol\theta).
\end{equation}
The same expression holds whether the settings are implemented in ``parallel", on different probes, or ``sequentially", on a single probe that is reinitialized after each use: in both cases the $N$ uses are independent.

\subsection{Criterion for the Removal of Sloppiness}
\label{sec:criterion}

\paragraph{Number of Settings --} As the main goal of the controlled models and design is to remove sloppiness, we also need to establish a general criterion that must be satisfied to achieve this. The design $\mu$ removes the sloppiness at $\boldsymbol\theta$, i.e. $\mathcal{I}_\mu(\boldsymbol\theta)$ is invertible, if and only if
\begin{equation}
  \label{eq:criterion}
  \bigcap_{c\,:\,\mu_c>0}\ker\mathcal{I}_c(\boldsymbol\theta)=\{0\}.
\end{equation}

The design removes the sloppiness if and only if no direction is blind for all the controls used. Mathematically speaking, since every $\mathcal{I}_c$ is positive semi-definite, $\mathbf{v}^{\mathsf T}\mathcal{I}_\mu\mathbf{v}=\sum_c\mu_c\,\mathbf{v}^{\mathsf T}\mathcal{I}_c\mathbf{v}$ vanishes if and only if $\mathbf{v}^{\mathsf T}\mathcal{I}_c\mathbf{v}=0$, i.e. $\mathcal{I}_c\mathbf{v}=0$, for every $c$ with $\mu_c>0$. The minimum number of settings required to remove sloppiness is related to the rank of each QFIM. As $\operatorname{rank}(A+B)\leq\operatorname{rank}A+\operatorname{rank}B$, a design that removes the sloppiness of a model with $p$ parameters have to contain
\begin{equation}
    \label{eq:nmin}
    n \geq n_{\min}=\Big\lceil\frac{p}{\max_c\operatorname{rank}\mathcal{I}_c}\Big\rceil
\end{equation}
distinct settings. For a fair comparison across different settings, each procedure is then allocated $M=N/n$ measurements. 

\paragraph{Blind Directions Criterion --} As for the number of different settings required, there is also a criterion related to the type of control to implement to remove sloppiness. To obtain the commutation criterion, we assume that the state of the controlled model can be expressed in terms of the strength of a parameter $\epsilon$. Particularly, let the control act as a known map of the parameters, $\rho_c(\boldsymbol\theta)=\rho_\epsilon(\boldsymbol\theta)=\rho\big(\boldsymbol\varphi_\epsilon(\boldsymbol\theta)\big)$ and let this map be associated with a known vector field $\boldsymbol\eta(\boldsymbol\theta)$ on the parameter space, defined by $\partial_\epsilon\boldsymbol\varphi_\epsilon(\boldsymbol\theta)=\boldsymbol\eta\big(\boldsymbol\varphi_\epsilon(\boldsymbol\theta)\big)$ with $\boldsymbol\varphi_0(\boldsymbol\theta)=\boldsymbol\theta$, so that $\boldsymbol\varphi_\epsilon(\boldsymbol\theta)=\boldsymbol\theta+\epsilon\,\boldsymbol\eta(\boldsymbol\theta)+O(\epsilon^2)$. The examples proposed in this paper are related to $\boldsymbol\eta=\hat{\mathbf{e}}_k$ for a shift and $\boldsymbol\eta=\theta_k\hat{\mathbf{e}}_k$ for a rescaling of $\theta_k$. As in the previous sections we consider $\mathbf{v}(\boldsymbol\theta)$ as the blind directions in the uncontrolled setting, $\mathcal{I}(\boldsymbol\theta)\,\mathbf{v}(\boldsymbol\theta)=0$, or equivalently, $\partial_{\mathbf{v}}\rho=0$. By the chain rule, $\partial_j\rho_c(\boldsymbol\theta)=\sum_i[D\boldsymbol\varphi_\epsilon(\boldsymbol\theta)]_{ij}\,\partial_i\rho\big|_{\boldsymbol\varphi_\epsilon(\boldsymbol\theta)}$, where we recall that $\partial_j=\partial/\partial\theta_j$ and $[D\boldsymbol\varphi_\epsilon(\boldsymbol\theta)]_{ij}=\partial(\varphi_\epsilon)_i/\partial\theta_j$ is the Jacobian matrix of the map, the QFIM can be written as
\begin{equation}
  \label{eq:controlled QFI}
  \mathcal{I}_c(\boldsymbol\theta)=D\boldsymbol\varphi_\epsilon(\boldsymbol\theta)^{\mathsf T}\,\mathcal{I}\big(\boldsymbol\varphi_\epsilon(\boldsymbol\theta)\big)\,D\boldsymbol\varphi_\epsilon(\boldsymbol\theta).
\end{equation}%
The blind directions of the controlled setting are $\ker\mathcal{I}_c(\boldsymbol\theta)=[D\boldsymbol\varphi_\epsilon(\boldsymbol\theta)]^{-1}\,\ker\mathcal{I}\big(\boldsymbol\varphi_\epsilon(\boldsymbol\theta)\big)$. In particular, $\mathbf{v}$ becomes the blind direction $\mathbf{v}_c(\boldsymbol\theta)=[D\boldsymbol\varphi_\epsilon(\boldsymbol\theta)]^{-1}\,\mathbf{v}\big(\boldsymbol\varphi_\epsilon(\boldsymbol\theta)\big)$ of the controlled setting, and the expansions $\big([D\boldsymbol\varphi_\epsilon]^{-1}\big)_{ij}=\delta_{ij}-\epsilon\,\partial_j\eta_i+O(\epsilon^2)$ and $v_i\big(\boldsymbol\varphi_\epsilon(\boldsymbol\theta)\big)=v_i+\epsilon\sum_j\eta_j\,\partial_jv_i+O(\epsilon^2)$ give, to first order in $\epsilon$,
\begin{equation}
  \label{eq:transported blind direction}
  \mathbf{v}_c=\mathbf{v}+\epsilon\,[\boldsymbol\eta,\mathbf{v}]_L+O(\epsilon^2),
\end{equation}
with $[\boldsymbol\eta,\mathbf{v}]_{L}=(\boldsymbol\eta\cdot\nabla)\mathbf{v}-(\mathbf{v}\cdot\nabla)\boldsymbol\eta$, where $\nabla=(\partial_1,\dots,\partial_p)$, i.e.\ $([\boldsymbol\eta,\mathbf{v}]_L)_i=\sum_j(\eta_j\,\partial_jv_i-v_j\,\partial_j\eta_i)$, the Lie bracket of $\boldsymbol\eta$ and $\mathbf{v}$. 
According to Eq.\eqref{eq:criterion}, using two independent probes, their QFIs add, since both are positive semi-definite, $\ker(\mathcal{I}+\mathcal{I}_c)=\ker\mathcal{I}\cap\ker\mathcal{I}_c$: a direction remains blind only if it is blind in both settings. A weak control, that allows perturbative expansion in $|\epsilon|$ therefore rotates $\mathbf{v}$ out of $\ker\mathcal{I}(\boldsymbol\theta)$ and removes it in combination with the uncontrolled setting, if and only if
\begin{equation}
  \label{eq:commutation criterion}
  [\boldsymbol\eta,\mathbf{v}]_L(\boldsymbol\theta)\notin\ker\mathcal{I}(\boldsymbol\theta)\iff\partial_{[\boldsymbol\eta,\mathbf{v}]_L}\rho\neq0;
\end{equation}

For the models proposed in this paper, and more generally for different statistical models, we require different controls. (i) For a linear combination, $x=\sum_ia_i\theta_i$, with $\nabla x=\mathbf{a}=(a_1,\dots,a_p)$, the blind directions are the constant vectors $\mathbf{v}$ with $\mathbf{a}\cdot\mathbf{v}=0$. A shift in a parameter gives $[\hat{\mathbf{e}}_k,\mathbf{v}]_L=0$, as it only adds the known constant $a_k\epsilon$ to $x$, while a rescaling gives $[\theta_k\hat{\mathbf{e}}_k,\mathbf{v}]_L=-v_k\hat{\mathbf{e}}_k$, which is not blind for $a_kv_k\neq0$. (ii) For a product or ratio, $x=\prod_i\theta_i^{\gamma_i}$, with $\theta_i\neq0$ and $\partial_ix=\gamma_i\,x/\theta_i$, the blind directions are generated by $\boldsymbol\xi=\sum_i\beta_i\theta_i\hat{\mathbf{e}}_i$. Those directions commute with every rescaling, $[\theta_k\hat{\mathbf{e}}_k,\boldsymbol\xi]_L=0$, while a shift gives $[\hat{\mathbf{e}}_k,\boldsymbol\xi]_L=\beta_k\hat{\mathbf{e}}_k$, which is not blind for $\gamma_k\beta_k\neq0$, as $\nabla x\cdot[\hat{\mathbf{e}}_k,\boldsymbol\xi]_L=\gamma_k\beta_k\,x/\theta_k$. (iii) For the distance from a sensor, the blind directions are generated by rotations of the source about the sensor, which do not commute with the translations produced by adding one or more displaced sensors. 

Beyond this criterion, various methods can be employed to reduce sloppiness. As we will see, alternating probes associated with different quantum states can also lead to the removal of sloppiness (see, for example, Sec.\ref{sec:many-body}).

\subsection{Compatibility}
\label{sec:compatibility}

Similar to the QFIM, also for the Uhlmann matrix $\mathcal{U}_{ab}=\Tr(\rho[\mathcal{L}_a,\mathcal{L}_b])/2i$ of Eq.\eqref{eq:Uhlmann multi supp} is additive:
\begin{equation}
  \label{eq:curvature design}
  \mathcal{U}_\mu(\boldsymbol\theta)=\sum_c\mu_c\,\mathcal{U}_c(\boldsymbol\theta) \, .
\end{equation} 
Generally speaking, we can say that the design inherits the compatibility condition of its components. Hence, if all the settings satisfy the weak commutativity condition $\mathcal{U}_c=0$, so does the extended model, and its quantum Cram\'er--Rao bound is asymptotically attainable. If, in addition, the SLDs commute within each setting, the bound is attained by local measurements on each probe use. Settings of rank one are always compatible, since all their SLDs are proportional to a single operator, $\mathcal{L}_a=(\partial_ax_c)\,\mathcal{L}_{x_c}$, so that multi-setting designs built from them, as all the examples of the main text, have commuting SLDs. The main goal of our design is to remove sloppiness, and eventual incompatibility may even increase along the formerly blind directions. This is the case of the self-calibrating coupling and time estimation protocol that we will discuss in Sec. \ref{sec:unitary single}. Nevertheless, the gain is structural, as we are enabling the multiparameter estimation of all the parameters in sloppy systems. 

\subsection{Single-setting and Multi-setting Designs}
\label{sec:classes}

Designs naturally fall into two different classes: 
\begin{enumerate}[label=(\roman*)]
    \item Single-setting designs: a control $c^*$ exists for which $\mathcal{I}_{c^*}$ is already invertible, so that the sloppiness is removed within each probe, as for scrambling \cite{Frigerio2025, Sharma2025, He2025}.
    \item Multi-setting designs: each setting is sloppy, but the blind directions differ from one setting to another, so sloppiness is removed only by combining them.
\end{enumerate}
In this work, the known transverse field on the thermal qubit (Sec. \ref{sec:transverse}) and a known additional generator for the unitary model (Sec. \ref{sec:unitary single}) provide single-setting alternatives to the multi-setting designs of the main text. Examples of multi-setting designs described in this text include source localization with a sensor network (Sec. \ref{sec:localization}) and the many-body examples provided (Sec. \ref{sec:many-body}). For some systems, both single- and multi-setting designs are suitable for removing sloppiness, and the choice depends on the resources available in the experimental setup. Nevertheless, multi-setting designs may be the only option when the encoding cannot be modified, as for probes at thermal equilibrium or in their ground state, where neither scrambling nor the choice of the input state is available. 

\subsection{Perturbative removal of sloppiness: derivation of Eq.(5) of the main text}
\label{sec:perturbative}

In this subsection, we derive Eq.(5) of the main text, which quantifies the amount of information recovered along a blind direction by a weak control. We then also discuss the results that follow from it, such as the role of single- or multi-setting designs, and a general extended derivation of the results. In this section, we shorten the notation introduced in the previous sections and refer to the controlled model as $\rho_\epsilon(\boldsymbol\theta) = \rho_\epsilon$, with $\rho_{\epsilon=0} = \rho$. To keep the notation simple, we also assume $\rho$ is full rank; for rank-deficient states, e.g., pure states, the same steps apply with the SLDs restricted to the support, provided the rank does not change as $\epsilon$ varies. Under these assumptions, we present, in several steps, how the control $\epsilon$ changes the rank of $\mathcal{I}$.

\paragraph{Step 1: SLD geometry of the state manifold.} Any variation of a quantum state can be expressed as a traceless Hermitian operator $A$. Its SLD $\mathcal{L}_A$ is the Hermitian solution of $A=\frac12\{\rho,\mathcal{L}_A\}$, which is unique for a full-rank $\rho$. By uniqueness, $\mathcal{L}_A$ is linear in $A$: for any other variation $B$ and $\alpha,\beta\in\mathbb{R}$, $\frac12\{\rho,\alpha\mathcal{L}_A+\beta\mathcal{L}_B\}=\alpha A+\beta B$, hence $\mathcal{L}_{\alpha A+\beta B}=\alpha\mathcal{L}_A+\beta\mathcal{L}_B$.
The SLD inner product
\begin{equation}
  \label{eq:SLD inner product}
  \langle A,B\rangle_\rho=\frac12\Tr\big(\rho\{\mathcal{L}_A,\mathcal{L}_B\}\big)=\Tr(A\,\mathcal{L}_B)=\Tr(B\,\mathcal{L}_A)
\end{equation}
is symmetric, bilinear, and positive definite, since $\langle A,A\rangle_\rho=\Tr(\rho \mathcal{L}_A^2)=\|\mathcal{L}_A\rho^{1/2}\|_2^2$ vanishes only for $\mathcal{L}_A\rho^{1/2}=0$ , i.e., for $A=0$, with $\|M\|_2=[\Tr(M^\dagger M)]^{1/2}$ the Hilbert--Schmidt norm. It therefore induces the norm $\|X\|_\rho=\langle X,X\rangle_\rho^{1/2}$, with $\|X\|_\rho^2=\Tr(X\,\mathcal{L}_X)=\Tr(\rho\,\mathcal{L}_X^2)$.
The QFI matrix is the Gram matrix of the derivatives of the state \cite{tsang2020}, $\mathcal{I}_{ab}=\langle\partial_a\rho,\partial_b\rho\rangle_\rho$, and, for any direction $\mathbf{u}\in\mathbb{R}^p$, $\mathbf{u}^{\mathsf T}\mathcal{I}\mathbf{u}=\|\partial_{\mathbf u}\rho\|^2_\rho$, with $\partial_{\mathbf u}\rho=\sum_au_a\partial_a\rho$. The tangent space of the model is $\mathcal{T}=\mathrm{span}\{\partial_a\rho\}$, and every variation of the state is split uniquely as $X=X_\parallel+X_\perp$, with $X_\parallel\in\mathcal{T}$ and $\langle X_\perp,\partial_a\rho\rangle_\rho=0$ for all $a$.
With this decomposition $\|X\|_\rho^2=\|X_\parallel\|_\rho^2+\|X_\perp\|_\rho^2$, since $\langle X_\parallel,X_\perp\rangle_\rho=0$. From now on, for simplicity of notation, we will omit the subscript $\rho$ in the definition of the norm $\|X\|^2=\|X_\parallel\|^2+\|X_\perp\|^2$.

\paragraph{Step 2: blind directions and the mixed derivative.} Since $\mathcal{I}$ is positive semi-definite, $\mathcal{I}\mathbf{v}=0$ if and only if $\mathbf{v}^{\mathsf T}\mathcal{I}\mathbf{v}=\|\partial_{\mathbf v}\rho\|^2_\rho=0$, i.e.  if and only if $\partial_{\mathbf v}\rho=0$. Consider now $\ker\mathcal{I}=\mathrm{span}\{\mathbf{v}\}$, with $|\mathbf{v}|=1$ (the case of several blind directions is discussed in Step 5). Since $\partial_{\mathbf v}\rho=0$, its Taylor expansion in $\epsilon$ starts at first order, and reads
\begin{equation}
  \label{eq:mixed derivative}
  \partial_{\mathbf v}\rho_\epsilon=\epsilon X+O(\epsilon^2),\qquad
  X=\partial_\epsilon\partial_{\mathbf v}\rho_\epsilon\big|_{\epsilon=0}=\partial_{\mathbf v}Y,\qquad
  Y=\partial_\epsilon\rho_\epsilon\big|_{\epsilon=0},
\end{equation}
where $\mathbf{v}$, that refers to the sloppy direction in the statistical model $\rho$ before the application of the control $\epsilon$, is kept fixed when differentiating with respect to $\epsilon$. The operator $Y$ is the infinitesimal change of the state produced by the control, and $X$ measures how this change varies along the blind direction. The derivatives along the other directions are only slightly modified, $\partial_a\rho_\epsilon=\partial_a\rho+O(\epsilon)$, and not in their leading order. 

\paragraph{Step 3: QFI matrix of the design in a suitable basis.} Let $\{\mathbf{t}_a\}_{a=1}^{p-1}$ be an orthonormal basis of the orthogonal complement of $\mathbf{v}$ in $\mathbb{R}^p$, and $\partial_a\equiv\partial_{\mathbf{t}_a}$ in the following. The complete orthonormal basis is then $(\mathbf{v},\mathbf{t}_1,\dots,\mathbf{t}_{p-1})$, and represents a suitable basis for writing the QFIM. For the original model, $\mathcal{I}_{\mathbf{v}\mathbf{v}}=\mathcal{I}_{\mathbf{v}a}=0$, because $\partial_{\mathbf v}\rho=0$, while $\mathcal{I}_{\mathcal{T}}\equiv(\mathcal{I}_{ab})$ is positive definite, since no orthogonal direction to $\mathbf{v}$ is associated with a null eigenvalue. Hence $\{\partial_a\rho\}_{a=1}^{p-1}$ is a basis of $\mathcal{T}$ with Gram matrix $\mathcal{I}_{\mathcal{T}}$, and the projection of $X$ onto $\mathcal{T}$ follows from the equations $\langle X-X_\parallel,\partial_b\rho\rangle_\rho=0$,
\begin{equation}
    \label{eq:parallel projection}
    X_\parallel=\sum_{a}c_a\,\partial_a\rho,\qquad
    \mathbf{c}=\mathcal{I}_{\mathcal{T}}^{-1}\mathbf{b},\qquad
    b_a=\langle X,\partial_a\rho\rangle_\rho,\qquad
    \|X_\parallel\|^2=\mathbf{c}^{\mathsf T}\mathcal{I}_{\mathcal{T}}\,\mathbf{c}=\mathbf{b}^{\mathsf T}\mathcal{I}_{\mathcal{T}}^{-1}\mathbf{b}.
\end{equation}
For the controlled model, the derivatives are evaluated at $\rho_\epsilon$, whose SLD inner product differs from that at $\rho$ by terms of order $\epsilon$. Using Eq.\eqref{eq:mixed derivative}, $(\mathcal{I}_\epsilon)_{\mathbf{v}\mathbf{v}}=\|\epsilon X+O(\epsilon^2)\|^2_{\rho_\epsilon}=\epsilon^2\|X\|^2+O(\epsilon^3)$, $(\mathcal{I}_\epsilon)_{\mathbf{v}a}=\epsilon\, b_a+O(\epsilon^2)$ and $(\mathcal{I}_\epsilon)_{ab}=\mathcal{I}_{ab}+O(\epsilon)$, where $\|\cdot\|$ and $b_a$ refer to $\rho$. If a fraction $\nu$ of the uses is devoted to $\rho_\epsilon$ and $1-\nu$ to $\rho$, the QFI matrix per use, $\mathcal{I}_\mu=(1-\nu)\mathcal{I}+\nu\mathcal{I}_\epsilon$, reads
\begin{equation}
  \label{eq:adapted block}
  \mathcal{I}_\mu=
  \begin{pmatrix}
    \nu\epsilon^2\|X\|^2+O(\epsilon^3) & \nu\epsilon\,\mathbf{b}^{\mathsf T}+O(\epsilon^2)\\[2pt]
    \nu\epsilon\,\mathbf{b}+O(\epsilon^2) & \mathcal{I}_{\mathcal{T}}+O(\epsilon)
  \end{pmatrix}.
\end{equation}
The uncontrolled setting contributes only to the lower-right block, which it shares with the controlled one.

\paragraph{Step 4: smallest eigenvalue.} For a symmetric block matrix with scalar entry $\alpha$, column $\boldsymbol\beta$ and invertible block $D$,
\begin{equation}
  \label{eq:secular}
  \det\begin{pmatrix}\alpha-\lambda&\boldsymbol\beta^{\mathsf T}\\ \boldsymbol\beta&D-\lambda\end{pmatrix}
  =\det(D-\lambda)\,\Big[\alpha-\lambda-\boldsymbol\beta^{\mathsf T}(D-\lambda)^{-1}\boldsymbol\beta\Big].
\end{equation}
In Eq.\eqref{eq:adapted block}, $\alpha=O(\epsilon^2)$, $\boldsymbol\beta=O(\epsilon)$ and $D=\mathcal{I}_{\mathcal{T}}+O(\epsilon)$ is positive definite.  The smallest eigenvalue is the Schur complement of the $\mathcal{I}_{\mathcal{T}}$ block,
\begin{equation}
  \label{eq:Schur complement}
  \lambda_{\min}(\mathcal{I}_\mu)=\nu\epsilon^2\|X\|^2-\nu^2\epsilon^2\,\mathbf{b}^{\mathsf T}\mathcal{I}_{\mathcal{T}}^{-1}\mathbf{b}+O(\epsilon^3),
\end{equation}
and, using Eq.\eqref{eq:parallel projection} and $\|X\|^2=\|X_\parallel\|^2+\|X_\perp\|^2$,
\begin{equation}
  \label{eq:explicit coefficient}
  \lambda_{\min}(\mathcal{I}_\mu)=\nu\epsilon^2\big[\|X\|^2-\nu\|X_\parallel\|^2\big]+O(\epsilon^3)
  =\nu\,\epsilon^2\Big[\|X_\perp\|^2+(1-\nu)\|X_\parallel\|^2\Big]+O(\epsilon^3),
\end{equation}
which is Eq.(5) of the main text. The expansion holds as long as $\epsilon$ is small compared with the scale over which $\mathcal{I}$ varies, e.g.\ $\lvert \epsilon \rvert \ll|\boldsymbol\theta|$ for scaling symmetries and $\epsilon\ll\pi|J_x-J_y|/N$ at the critical point of the XY chain (Sec. \ref{sec:many-body}). Beyond this regime, sloppiness can still be removed by considering higher-order expansions. In the following sections, we will even go beyond the perturbative results and calculate the exact formulas for some specific examples of $\mathcal{I}_\mu$, as in Secs. \ref{sec:thermo opt} and \ref{sec:unitary estimators}. 

\paragraph{Step 5: interpretation and multiple sloppy directions.} The results of Eq.\eqref{eq:explicit coefficient} mathematically explain the origin of the difference between single- and multi-setting designs. If the control has a component $X_\perp$, i.e., $\nu=1$, the sloppiness can be removed for a even for a single setting. The component $X_\parallel$, instead, only rotates the blind direction within the original manifold, and removes sloppiness only in a multi-setting design, as its contribution carries the factor $\nu(1-\nu)$, which vanishes if either setting is absent. When the control only acts tangentially, $\nu=1/2$ optimizes the allocation of resources, with $\lambda_{\min}=\epsilon^2\|X_\parallel\|^2/4$ per use. 

The information along the formerly blind direction $\mathbf{v}^{\mathsf T}\mathcal{I}_\mu\mathbf{v}=\nu\epsilon^2\|X\|^2$, is larger than $\lambda_{\min}$, since that direction mixes with the sensitive ones through the off-diagonal block. If $\ker\mathcal{I}$ has dimension $k>1$, with orthonormal basis $\{\mathbf{v}_i\}$ and $X_i=\partial_\epsilon\partial_{\mathbf{v}_i}\rho_\epsilon|_{\epsilon=0}$, the same steps, with $\alpha$ and $\boldsymbol\beta$ replaced by $k\times k$ and $k\times(p-k)$ blocks, show that the $k$ smallest eigenvalues of $\mathcal{I}_\mu$ are, up to $O(\epsilon^3)$, those of $\nu\epsilon^2[G_\perp+(1-\nu)G_\parallel]$, with $(G_\perp)_{ij}=\langle X_{i\perp},X_{j\perp}\rangle_\rho$ and $(G_\parallel)_{ij}=\langle X_{i\parallel},X_{j\parallel}\rangle_\rho$; a single setting removes all the blind directions if and only if $G_\perp$ is invertible. 

\paragraph{Step 6: known shift of a parameter.} For a known shift of $\theta_k$, $\rho_\epsilon(\boldsymbol\theta)=\rho(\boldsymbol\theta+\epsilon\hat{\mathbf{e}}_k)$, the infinitesimal effect of the control is $Y=\partial_k\rho$, and Eq.\eqref{eq:mixed derivative} gives $X=\partial_{\mathbf v}\partial_k\rho=\sum_bv_b\,\partial_k\partial_b\rho$, where the indices now refer to the original coordinates. Since $\mathbf{v}(\boldsymbol\theta)$ is blind at every point (see Sec.\ref{sec:symmetry}), $\sum_bv_b(\boldsymbol\theta)\,\partial_b\rho(\boldsymbol\theta)=0$ identically in $\boldsymbol\theta$, and its derivative with respect to $\theta_k$ gives
\begin{equation}
  \label{eq:X shift}
  \sum_b(\partial_kv_b)\,\partial_b\rho+\sum_bv_b\,\partial_k\partial_b\rho=0
  \qquad\Longrightarrow\qquad
  X=-(\partial_k\mathbf{v})\cdot\nabla\rho=-\sum_b(\partial_kv_b)\,\partial_b\rho .
\end{equation}
$X$ is thus a combination of the derivatives of the state, i.e.  it is purely tangential: $X_\perp=0$, $X_\parallel=X$ and $\|X\|^2=(\partial_k\mathbf{v})^{\mathsf T}\mathcal{I}\,(\partial_k\mathbf{v})$, so that Eq.\eqref{eq:explicit coefficient} gives
\begin{equation}
  \label{eq:lambda shift}
  \lambda_{\min}(\mathcal{I}_\mu)=\nu(1-\nu)\,\epsilon^2\,(\partial_k\mathbf{v})^{\mathsf T}\mathcal{I}\,(\partial_k\mathbf{v})+O(\epsilon^3).
\end{equation}
Eq.\eqref{eq:lambda shift} is therefore set by the rotation $\epsilon\,\partial_k\mathbf{v}$ of the blind direction along the shifted parameter. Since $|\mathbf{v}|=1$, $\partial_k\mathbf{v}$ is orthogonal to $\mathbf{v}$, and any component along $\mathbf{v}$ would anyway not contribute, as $\mathcal{I}\mathbf{v}=0$. 

The shift in a parameter is a useful tool in sloppiness removal, as it does not depend on the form of $\rho(\boldsymbol\theta)$. Let the parameters enter the Hamiltonian linearly through known operators, $H(\boldsymbol\theta)=H_0+\sum_j\theta_jh_j$, as for the gap of the thermal qubit, $h_\Delta=(\mathbb{1}-\sigma_z)/2$, the coupling of the unitary model, $h_g=H$, and the couplings and the field of the spin chains of Sec. \ref{sec:many-body}. Adding the known term $\epsilon h_k$ gives exactly $H(\boldsymbol\theta)+\epsilon h_k=H(\boldsymbol\theta+\epsilon\hat{\mathbf{e}}_k)$, whatever the preparation. Parameters that do not multiply a known operator, such as the temperature or the interaction time, can also be shifted by a known amount by changing the bath or the duration of the protocol, and then rely on knowledge of how the preparation depends on them.

\paragraph{Step 7: multiplicative versus additive symmetries.} Eq.\eqref{eq:lambda shift} vanishes if and only if $\partial_k\mathbf{v}\in\ker\mathcal{I}$, i.e.  if the blind direction does not rotate along $\theta_k$. For an additive symmetry, the state depends on a linear combination $x=\sum_ia_i\theta_i$, as for phases in series, $x=\phi_1+\phi_2$. Then $\mathcal{I}=Q_x\,\mathbf{a}\mathbf{a}^{\mathsf T}$, the blind directions are the vectors orthogonal to $\mathbf{a}$, the same at every point, and $\partial_k\mathbf{v}=0$: shifts give no information at order $\epsilon^2$ and, in fact, at any order, since the shifted model depends on $x+\epsilon a_k$, whose gradient is still $\mathbf{a}$. For a multiplicative symmetry, instead, the blind directions rotate. If the state is invariant under the dilations $\boldsymbol\theta\to c\boldsymbol\theta$, as for $\Delta/T$ and for the ground states of Hamiltonians linear in the parameters, then $\mathcal{I}\boldsymbol\theta=0$, $\mathbf{v}=\boldsymbol\theta/|\boldsymbol\theta|$, and
\begin{equation}
  \label{eq:lambda scaling}
  \partial_k\mathbf{v}=\frac{\hat{\mathbf{e}}_k}{|\boldsymbol\theta|}-\frac{\theta_k\,\boldsymbol\theta}{|\boldsymbol\theta|^3},
  \qquad
  \lambda_{\min}(\mathcal{I}_\mu)=\nu(1-\nu)\,\epsilon^2\,\frac{\mathcal{I}_{kk}}{|\boldsymbol\theta|^2}+O(\epsilon^3),
\end{equation}
where we used $\mathcal{I}\boldsymbol\theta=0$; the result is non-zero whenever the state depends on $\theta_k$. Additive symmetries are broken instead by a known rescaling of one of the terms, which changes the coefficients $a_i$: for a control generated by the vector field $\boldsymbol\eta$, the derivation of Step 6 gives $X=-[\boldsymbol\eta,\mathbf{v}]_{L}\cdot\nabla\rho$, which reduces to Eq.\eqref{eq:X shift} for $\boldsymbol\eta=\hat{\mathbf{e}}_k$, and a rescaling of $\phi_1$, $\boldsymbol\eta=\phi_1\hat{\mathbf{e}}_1$, gives $[\boldsymbol\eta,\mathbf{v}]_{L}=-\hat{\mathbf{e}}_1/\sqrt2$ for $\mathbf{v}=(1,-1)^{\mathsf T}/\sqrt2$, and thus $\lambda_{\min}=\nu(1-\nu)\epsilon^2Q/2$, with $Q$ the QFI of the total phase.

\subsection{Optimal designs}
\label{sec:optimal designs}

After defining the protocol, it is worth noting that the design can be optimized for different figures of merit, as it was done with classical experiments \cite{Pukelsheim2006}. Among all possible optimizations, we mainly focus on optimizing the weighted quantum Cram\'er--Rao bound and minimizing the Holevo bound. Unlike the classical procedure, here we also have to deal with the parameter incompatibility and the Uhlmann incompatibility matrix. The maximization then depends on three main quantities: $\mathcal{I}$, $\mathcal{U}$ and $W$. The simple maximization of $\Tr{\mathcal{I}^{-1}}$ may not be sufficient to optimize the multiparameter estimation protocol, as incompatibility of different weights may lead to different optimal conditions. Mathematically, the optimization aims to minimize Eq.\eqref{eq:Holevo multi supp}, and, independently of the system, can be summarized as:

\begin{enumerate}[label=(\roman*)]
    \item $\mathcal{I}^{-1}_{\mu}$: \emph{Optimization} of the control such that the eigenvalues of the QFI matrix are maximized; and according to Eq.\eqref{eq:explicit coefficient} the optimization may also concern the fraction of probes devoted to the control $\nu$.
    
    \item $\mathcal{U}_{\mu}$:  \emph{Minimization} of the incompatibility according to Eq.\eqref{eq:Holevo multi supp}. 

    \item $W$: \emph{Weight} of matrix $W$ can change the optimization of the elements of $\mathcal{I}_{\mu}$ and $\mathcal{U}_{\mu}$, giving more or less importance to one specific parameter. 
    
\end{enumerate}

Different systems are associated with different optimization procedures. In the following, we focus on specific examples related to those presented in the paper.

\textit{Rank-one multi-settings.} In the main text, we focus on the multi-setting design for the thermal qubit, the calibration of a quantum gate, and signal triangulation, which are all examples of rank-one multi-settings. In those specific examples, the underlying statistical model depends on a single parameter $x_c$, whose SLD $\mathcal{L}_{x_c}$ acts on its own probes. The SLDs of the design, $\mathcal{L}_a=\sum_c(\partial_ax_c)\,\mathcal{L}_{x_c}$, therefore, commute, leading to a null Uhlmann matrix. The optimal parameter estimation is then attained by estimating each $x_c$ with its optimal single-parameter measurement, as $N\mu_c\operatorname{Var}(\hat x_c)\to1/Q_c$ for $N$ probe uses, and inverting the map $\boldsymbol\theta\mapsto\mathbf{x}(\boldsymbol\theta)$. In this specific condition, the optimal design then should minimize $ \Tr\big(W\mathcal{I}_\mu^{-1}\big)$.

\section{Summary of the examples proposed}
\label{sec:examples}

Table \ref{tab:examples} summarizes the examples of the main text and of this Supplementary Material within the general framework. For each system, we also include the control needed to remove the sloppiness; explicit derivations and mathematical details can be found in the corresponding Sections. For certain physical systems, we propose removing sloppiness in a single- or multi-setting design, depending on the resources available (see the examples of agnostic quantum thermometry in Sec.\ref{sec:AQT} or the self-calibrating coupling and time estimation in Sec.\ref{sec:S-CQCaTE}). In other examples, such as the source localization with a sensor network (Sec.\ref{sec:localization}), the multi-setting design arises naturally. We also discuss the removal of sloppiness in many-body Hamiltonians, such as the ground state of an anisotropic XY spin chain or for a GHZ probe for a Commuting Ising chain, in Sec.\ref{sec:many-body}. The two additional examples of this Supplementary Material, discussed in Secs. \ref{sec:phases} and \ref{sec:loss noise} illustrate examples in which both single- and multi-setting designs can remove sloppiness, also for continuous-variable systems and prototypical systems for scrambling procedures.

\begin{table}[ht]
    \centering
    \begin{tabular}{lcccc}
      \hline\hline
      Example & Parameters & Control & $\operatorname{rank}\mathcal{I}_c$ & Settings \\
      \hline
      Thermal qubit & $(\Delta,T)$ & gap (or temperature) shift & 1 & 2 \\
      Thermal qubit, single-setting & $(\Delta,T)$ & transverse field in Hamiltonian & 2 & 1 \\
      Coupling and time & $(g,t)$ & coupling (or time) shift & 1 & 2 \\
      Coupling and time, single-setting & $(g,t)$ & additional Hamiltonian term & 2 & 1 \\
      Source localization & $(r,\theta,\phi)$ & sensor position & 1 & 3 \\
      XY chain in a transverse field & $(J_x,J_y,h)$ & field shift & 2 & 2 \\
      GHZ probe for Commuting Ising Chain & $(\theta_1, \theta_2)$ & Initial Probe & 1 & 2 \\
      Separable probe for Commuting Ising Chain & $(\theta_1, \theta_2)$ & Initial Probe & 2 & 1 \\
      Phases in series (Supplementary Material) & $(\phi_1,\phi_2)$ & rescaling of $\phi_1$ & 1 & 2 \\
      Phases in series, single-setting & $(\phi_1,\phi_2)$ & scrambling & 2 & 1 \\
      Loss and noise (Supplementary Material) & $(\eta,N_E)$ & input photon number & 1 & 2 \\
      Loss and noise, single-setting & $(\eta,N_E)$ & coherent input & 2 & 1 \\
      \hline\hline
    \end{tabular}
    \caption{Summary of the examples of the main text and of this Supplementary Material within the general framework. For each example, we report the parameters that define it, the control used, the rank of the QFI, and the number of settings required to remove sloppiness.}
    \label{tab:examples}
\end{table}

\section{Gap-Agnostic Quantum Thermometry}
\label{sec:AQT}

\subsection{Model, sloppiness and two-setting design}
\label{sec:thermo design}

After defining the model's general theory, we now consider a specific application in quantum thermometry. Consider a thermal qubit with Hamiltonian $H = \nicefrac{\Delta}{2} \left( \mathbb{1} - \sigma_z \right)$ and $\beta = \nicefrac{1}{T}$, where $\Delta$ is the gap and $T$ the temperature. The thermal state is defined as $\rho(\Delta,T) = \frac{e^{-\beta H}}{\mathcal{Z}} = p_0\proj{0}+p_1\proj{1}$ where $\mathcal{Z} = 1 + e^{-\beta \Delta}$ is the partition function, $p_0=\frac{1}{1+e^{-\Delta/T}}$ and $p_1=\frac{1}{e^{\Delta/T}+1}$. The elements of the QFI matrix of this model can be calculated according to $\mathcal{I}_{a,b} = \frac{\partial_a p_1 \partial_b p_1}{p_1(1-p_1)}$ where $(\theta_a, \theta_b) = (\Delta,T)$, leading to
\begin{align}
  \mathcal{I}_{\Delta\Delta}&=\frac{1}{4T^2\cosh^2(\Delta/2T)}, \nonumber \\
  \mathcal{I}_{\Delta T}&=\mathcal{I}_{T\Delta}=-\frac{\Delta}{4T^3\cosh^2(\Delta/2T)},\\
  \mathcal{I}_{TT}&=\frac{\Delta^2}{4T^4\cosh^2(\Delta/2T)} \, . \nonumber
\end{align}
The QFIM can then be expressed as
\begin{equation}
  \mathcal{I}=\frac{1}{4T^4\cosh^2(\Delta/2T)}
  \begin{pmatrix}
    T^2 & -\Delta T\\
    -\Delta T & \Delta^2
  \end{pmatrix}\;
\end{equation}
and its determinant and the trace are, respectively,
\begin{equation}
  \det \mathcal{I}=0,\qquad
  \Tr \mathcal{I}=\frac{\Delta^2+T^2}{4T^4\cosh^2(\Delta/2T)},
\end{equation}
meaning that the QFI matrix is singular and the model is sloppy. The eigenvalues and eigenvectors of the matrix are
\begin{align}
  \lambda_+&=\frac{\Delta^2+T^2}{4T^4\cosh^2(\Delta/2T)},
  &\vv_+&=\frac{1}{\sqrt{\Delta^2+T^2}}\begin{pmatrix}T\\-\Delta\end{pmatrix},\\[4pt]
  \lambda_-&=0,
  &\vv_-&=\frac{1}{\sqrt{\Delta^2+T^2}}\begin{pmatrix}\Delta\\T\end{pmatrix}.
\end{align}
This means that any variation of the parameters $(\Delta, T)$ along the direction $\vv_-$ does not lead to any variation of the state $\rho(\Delta, T)$. Conversely, a variation along the direction $\vv_+$ produces the maximal variation of the state $\rho(\Delta, T)$. Since QFI is a property of the state, no choice of basis measurement will remove or mitigate the sloppiness of the model. 

For the thermal state $\rho(\Delta + \epsilon, T)$, the model is again sloppy. Indeed, in this condition the thermal state depends on the probabilities $p_{0}^{\epsilon}=\frac{1}{1+e^{-(\Delta+\epsilon)/T}}$ and $p_{1}^{\epsilon}=\frac{1}{e^{(\Delta+\epsilon)/T}+1}$, leading to the elements of the QFI matrix in the form
\begin{align}
    (\mathcal{I}_\epsilon)_{\Delta\Delta}&=\frac{1}{4T^2\cosh^2[(\Delta+\epsilon)/2T]}, \nonumber \\
    (\mathcal{I}_\epsilon)_{\Delta T}&=(\mathcal{I}_\epsilon)_{T\Delta}=-\frac{\Delta+\epsilon}{4T^3\cosh^2[(\Delta+\epsilon)/2T]},\\
    (\mathcal{I}_\epsilon)_{TT}&=\frac{(\Delta+\epsilon)^2}{4T^4\cosh^2[(\Delta+\epsilon)/2T]} \nonumber \,.
\end{align}
Overall, the QFI matrix reads
\begin{equation}
  \mathcal{I}_\epsilon=\frac{1}{4T^4\cosh^2[(\Delta+\epsilon)/2T]}
  \begin{pmatrix}
    T^2 & -(\Delta+\epsilon)T\\
    -(\Delta+\epsilon)T & (\Delta+\epsilon)^2
  \end{pmatrix}
\end{equation}
with determinant and trace 
\begin{equation}
  \det \mathcal{I}_\epsilon=0,\qquad
  \Tr \mathcal{I}_\epsilon=\frac{(\Delta+\epsilon)^2+T^2}{4T^4\cosh^2[(\Delta+\epsilon)/2T]},
\end{equation}
meaning that the QFI matrix is again singular and the model is sloppy. The eigenvalues and eigenvectors of the matrix are
\begin{align}
  \lambda^{\epsilon}_+&=\frac{(\Delta+\epsilon)^2+T^2}{4T^4\cosh^2[(\Delta+\epsilon)/2T]},
  &\vv^{\epsilon}_+&=\frac{1}{\sqrt{(\Delta+\epsilon)^2+T^2}}
           \begin{pmatrix}T\\-(\Delta+\epsilon)\end{pmatrix},\\[4pt]
  \lambda^{\epsilon}_-&=0,
  &\vv^{\epsilon}_-&=\frac{1}{\sqrt{(\Delta+\epsilon)^2+T^2}}
           \begin{pmatrix}\Delta+\epsilon\\T\end{pmatrix}.
\end{align}
The model retains the same fundamental properties of $\rho(\Delta, T)$, with $\epsilon$ that modifies only the value of $\lambda^{\epsilon}_+$ and the direction $\vv^{\epsilon}_\pm$. Nevertheless, these modifications are fundamental in removing the sloppiness. Indeed, considering the composite model
\begin{equation}
    \label{eq:composite model thermal qubit}
    \varrho_\mu(\Delta, T) = \rho(\Delta,T)\otimes\rho(\Delta+\epsilon,T),
\end{equation} 
obtained by tensoring the $\epsilon$-shifted copy $\rho(\Delta + \epsilon, T)$ to the thermal qubit defined by $\rho(\Delta, T)$ the overall system is non-sloppy. In fact, the QFI matrix of the model is
\begin{equation}
    \label{eq:composite model thermal qubit qfi}
    \mathcal{I}_{\mu} = \mathcal{I}[\varrho_\mu(\Delta, T)] = \mathcal{I}[\rho(\Delta, T)] + \mathcal{I}_{\epsilon}[\rho(\Delta + \epsilon, T)]
\end{equation} 
which has elements
\begin{align}
  (\mathcal{I}_{\mu})_{\Delta\Delta}&=\frac{1}{4T^2}\left[\frac{1}{\cosh^2(\Delta/2T)}
     +\frac{1}{\cosh^2[(\Delta+\epsilon)/2T]}\right], \nonumber \\
  (\mathcal{I}_{\mu})_{\Delta T}&=(\mathcal{I}_{\mu})_{T \Delta}=-\frac{1}{4T^3}\left[\frac{\Delta}{\cosh^2(\Delta/2T)}
     +\frac{\Delta+\epsilon}{\cosh^2[(\Delta+\epsilon)/2T]}\right],\\
  (\mathcal{I}_{\mu})_{TT}&=\frac{1}{4T^4}\left[\frac{\Delta^2}{\cosh^2(\Delta/2T)}
     +\frac{(\Delta+\epsilon)^2}{\cosh^2[(\Delta+\epsilon)/2T]}\right]. \nonumber
\end{align}
The QFIM can then be rewritten as
\begin{equation}
  \mathcal{I}_{\mu}=\frac{1}{4T^4}
  \begin{pmatrix}
    (w_1+w_2)\,T^2 & -T\,(w_1\Delta+w_2(\Delta + \epsilon))\\[2pt]
    -T\,(w_1\Delta+w_2(\Delta + \epsilon)) & w_1\Delta^2+w_2(\Delta + \epsilon)^2
  \end{pmatrix}
\end{equation}
where, for simplicity of notation, we have introduced the quantities $ w_1\equiv\frac{1}{\cosh^2(\Delta/2T)}=4p_0 p_1$ and $w_2\equiv\frac{1}{\cosh^2((\Delta + \epsilon)/2T)}=4p_0^{\epsilon}p_1^{\epsilon}$. As anticipated, $\mathcal{I}_{\mu}$, is not sloppy anymore as 
\begin{align}
  &\det (\mathcal{I}_{\mu}) = \frac{\epsilon^2}{ 16 \cosh^2[\Delta/2T] \cosh^2[(\Delta+\epsilon)/2T]  T^6} = \frac{ w_1 w_2 \epsilon^2}{ 16 T^6} \nonumber \\
  &\Tr (\mathcal{I}_{\mu}) = \frac{1}{4T^4} \left( \frac{\Delta^2+T^2}{\cosh^2[\Delta/2T]}  + \frac{(\Delta+\epsilon)^2+T^2}{\cosh^2[(\Delta+\epsilon)/2T]} \right) = \frac{1}{4T^4} \left( (\Delta^2+T^2)w_1  + ((\Delta+\epsilon)^2+T^2)w_2 \right) \, ,
\end{align}
and indeed none of its eigenvalues are zero, as 
\begin{align}
  \lambda^{\mu}_+&=\frac{S + R}{8T^4},
  &\vv^{\mu}_+&=\frac{1}{\sqrt{2R(R+G)}}\begin{pmatrix}R+G\\-2K\end{pmatrix},\\[4pt]
  \lambda^{\mu}_-&=\frac{S - R}{8T^4},
  &\vv^{\mu}_-&=\frac{1}{\sqrt{2R(R-G)}}\begin{pmatrix}R-G\\2K\end{pmatrix}.
\end{align}
with 
\begin{align}
    &S\equiv w_1\,(T^2+\Delta^2)+w_2\,(T^2+(\Delta + \epsilon)^2), \nonumber \\
    &R\equiv \sqrt{S^2-4w_1w_2\epsilon^2T^2}=\sqrt{G^2+4K^2}, \nonumber \\
    &G\equiv w_1(T^2-\Delta^2)+w_2(T^2-(\Delta + \epsilon)^2)=4T^4\big[(\mathcal{I}_{\mu})_{\Delta\Delta}-(\mathcal{I}_{\mu})_{TT}\big], \nonumber \\
    &K\equiv T\,(w_1\Delta+w_2(\Delta + \epsilon))=-4T^4\,(\mathcal{I}_{\mu})_{\Delta T}.
\end{align}
Overall, the model obtained by summing two sloppy models is no longer sloppy, enabling joint estimation of the qubit's energy gap and temperature. This is related to the fact that the sensitive directions of the two states $\rho(\Delta, T)$ and $\rho(\Delta+\epsilon, T)$ are not parallel, so that the global state $\varrho_\mu(\Delta, T)$ is sensitive to a variation in every direction in the parameter space. 

Moreover, since $\varrho_\mu(\Delta, T)$ is diagonal in the product eigenbasis $\{\ket{ij}\}_{i,j=0,1}$, which does not depend on the parameters, the SLDs of $\Delta$ and $T$ are diagonal in the same basis and commute. In particular, $\mathcal{L}_\Delta=-(N_{\mu}-\langle N_{\mu}\rangle)/T$ and $\mathcal{L}_T=(H_{\mu}-\langle H_{\mu}\rangle)/T^2$, where $N_{\mu}=\proj{1}\otimes\mathbb{1}+\mathbb{1}\otimes\proj{1}$ is the total number of excitations and $H_{\mu}=\Delta\proj{1}\otimes\mathbb{1}+(\Delta+\epsilon)\,\mathbb{1}\otimes\proj{1}$ is the total Hamiltonian. Hence $\Tr\big(\varrho_\mu\,[\mathcal{L}_\Delta,\mathcal{L}_T]\big)=0$, and the multiparameter quantum Cram\'er--Rao bound $\operatorname{Cov}(\hat{\boldsymbol\theta})\geq \mathcal{I}_{\mu}^{-1}/M$, with $\boldsymbol\theta=(\Delta, T)$ and $M=N/2$, can be saturated by local energy measurements on each qubit. The procedure does not depend on the unknown parameters, and the inverse QFI matrix reads
\begin{equation}
    \mathcal{I}_{\mu}^{-1}=\frac{4T^2}{w_1w_2\,\epsilon^2}
    \begin{pmatrix}
      w_1\Delta^2+w_2(\Delta+\epsilon)^2 & T\,[w_1\Delta+w_2(\Delta+\epsilon)]\\[2pt]
      T\,[w_1\Delta+w_2(\Delta+\epsilon)] & (w_1+w_2)\,T^2
    \end{pmatrix},
\end{equation}
and diverges as $1/\epsilon^2$ for $\epsilon\to0$, consistent with the sloppiness of a single thermal qubit. For small $\epsilon$, $R=S-2w_1w_2\epsilon^2T^2/S+O(\epsilon^4)$, so that $\lambda^{\mu}_-=w_1w_2\epsilon^2/(4T^2S)+O(\epsilon^4)\simeq w_1\epsilon^2/[8T^2(\Delta^2+T^2)]$, since $S\to2w_1(\Delta^2+T^2)$. This is the value quoted in the main text and agrees with Eq.\eqref{eq:explicit coefficient}. Each probe depends only on one effective parameter $x_1=\Delta/T$ and $x_2=(\Delta+\epsilon)/T$, and the difference $x_2-x_1=\epsilon/T$ does not depend on $\Delta$; the known shift acts as a thermometer and allows the estimation of the gap and temperature. Indeed, from the estimation of $x_1$ and $x_2$ it is possible to estimate $\Delta$ and $T$ through the transformations $\hat T=\frac{\epsilon}{\hat x_2-\hat x_1}$, and $\hat\Delta=\hat x_1\hat T=\frac{\epsilon\,\hat x_1}{\hat x_2-\hat x_1}$. Practically speaking, energy-gap tuning can be experimentally implemented, even adiabatically, in various platforms, including superconducting qubits or, in general, spin-1/2 systems, by controlling external parameters such as magnetic fields, gate voltages, or microwave fields, or any parameter that controls $\Delta$.

The same procedure can be performed according to $\Tilde{\varrho}_\mu(\Delta, T) = \rho(\Delta, T)\otimes\rho(\Delta, T+\epsilon)$, leading to similar results and providing an easy implementation of the protocol: the temperature estimation procedure is repeated with a known shift in the temperature $\epsilon$, providing an experimentally accessible realization of our gap-agnostic quantum thermometry procedure.

\subsection{Optimization of the shift}
\label{sec:thermo opt}

The limit on precision for the pair of probes depends on $x=\Delta / T$ and the shift $s=\epsilon/T$. 
\begin{align}
  \frac{M\operatorname{Var}(\hat T)}{T^2}&\geq B_T=\frac{4}{s^2}\Big[\cosh^2\frac{x}{2}+\cosh^2\frac{x+s}{2}\Big],\nonumber\\
  \frac{M\operatorname{Var}(\hat\Delta)}{\Delta^2}&\geq B_\Delta=\frac{4}{s^2x^2}\Big[(x+s)^2\cosh^2\frac{x}{2}+x^2\cosh^2\frac{x+s}{2}\Big].
  \label{eq:BT BD}
\end{align}
as also presented in Eqs.(7) and (8) in the main text. The optimal value of $\epsilon$ that minimizes $B_T$ in general depends on both $\Delta$ and $T$, as it must satisfy the transcendental equation $s\sinh(x+s) = 2\left[\cosh(x)+\cosh(x+s)+2\right]$, and then adaptive strategies should be implemented to optimize the multi-setting design. Similar conditions, according to the solution of $s\left[ 2(x+s)\cosh^2\frac{x}{2} +\frac{x^2}{2}\sinh(x+s) \right] = 2\left[ (x+s)^2\cosh^2\frac{x}{2} +x^2\cosh^2\frac{x+s}{2} \right]$, follow for the minimization of $B_\Delta$. Then, optimizing the multiparameter estimation involves different values of $\epsilon$ depending on the weight matrix $W$, $\Delta$ and $T$ and requires a case-by-case analysis.

\subsection{Single-setting design with a known transverse field}
\label{sec:transverse}

The multi-setting design for thermal probes is a suitable choice whenever no control on the system can be applied before thermalization. Nevertheless, a single-setting alternative exists, as a known transverse term makes even a single qubit non-sloppy. With $H_\epsilon=\frac\Delta2(\mathbb{1}-\sigma_z)+\frac\epsilon2\sigma_x$, the thermal state is $\rho=\frac12(\mathbb{1}+\mathbf{r}\cdot\boldsymbol\sigma)$, with Bloch vector $\mathbf{r}=-\tau\,\hat{\mathbf{n}}$, $\tau=\tanh(\Omega/2T)$, $\hat{\mathbf{n}}=(\epsilon,0,-\Delta)/\Omega$ and $\Omega=(\Delta^2+\epsilon^2)^{1/2}$. In Bloch representation \cite{zhong2013fisher}, the elements of the QFIM can be written as $\mathcal{I}_{ab}=\partial_a\mathbf{r}\cdot\partial_b\mathbf{r}+(\mathbf{r}\cdot\partial_a\mathbf{r})(\mathbf{r}\cdot\partial_b\mathbf{r})/(1-r^2)$ leading to 
\begin{equation}
  \label{eq:QFIM transverse}
  \mathcal{I}=\frac{\mathbf{w}\mathbf{w}^{\mathsf T}}{4T^4\cosh^2(\Omega/2T)}
  +\frac{\epsilon^2\tanh^2(\Omega/2T)}{\Omega^4}\,\hat{\mathbf{e}}_\Delta\hat{\mathbf{e}}_\Delta^{\mathsf T},
  \qquad \mathbf{w}=\Big(\frac{T\Delta}{\Omega},-\Omega\Big)^{\mathsf T},
\end{equation}
Then 
\begin{align}
  &\det\mathcal{I}=\frac{\epsilon^2\tanh^2(\Omega/2T)}{4T^4\Omega^2\cosh^2(\Omega/2T)}, \nonumber \\ 
  &M\operatorname{Var}(\hat\Delta)\geq\frac{\Omega^4}{\epsilon^2\tanh^2(\Omega/2T)}, \qquad \frac{M\operatorname{Var}(\hat T)}{T^2}\geq\frac{\Delta^2}{\epsilon^2\tanh^2(\Omega/2T)}+\frac{4T^2\cosh^2(\Omega/2T)}{\Omega^2},
  \label{eq:bounds transverse}
\end{align}
with $M=N$, and the bounds on $\Delta$ and $T$ diverge as $\epsilon^{-2}$. The transverse field rotates the eigenbasis of the unperturbed model: for $\mathbf{v}=\vv_-$, $\partial_{\mathbf v}\mathbf{r}=\epsilon\tanh(\Delta/2T)\,\hat{\mathbf{x}}/(\Delta|\boldsymbol\theta|)+O(\epsilon^2)$, with $|\boldsymbol\theta|=(\Delta^2+T^2)^{1/2}$, so that $X=X_\perp=\tanh(\Delta/2T)\,\sigma_x/(2\Delta|\boldsymbol\theta|)$ is orthogonal to the tangent space spanned by $\sigma_z$, and $\lambda_{\min}=\epsilon^2\|X_\perp\|^2=\epsilon^2\tanh^2(\Delta/2T)/[\Delta^2(\Delta^2+T^2)]$. The per-use value of the two-setting gap shift is $\epsilon^2/[16T^2\cosh^2(\Delta/2T)\,|\boldsymbol\theta|^2]$, and their ratio is $16T^2\sinh^2(\Delta/2T)/\Delta^2=4\sinh^2y/y^2\geq4$, with $y=\Delta/2T$, as quoted in the main text. The state is associated with a null Uhlmann matrix $\mathcal{U}=0$ \cite{cavazzoni2026quantum}, and the matrix bound is asymptotically attainable with collective measurements on many copies. The optimal measurement for a general non-pure qubit has the form \cite{chapeau2015optimized,ragazzi2024generalized}
\begin{equation}
    \label{eq:sld qubit}
    \mathcal{L}_a = -\frac{\mathbf{r}\cdot\partial_a \mathbf{r}} {1-|\mathbf{r}|^2} \mathbb{1} + \left[ \partial_a\mathbf{r} + \frac{\mathbf{r}\cdot\partial_a\mathbf{r}} {1- |\mathbf{r}|^2}\mathbf{r} \right]\cdot\boldsymbol{\sigma}
\end{equation}
and, because of the structure of the Bloch vector $\mathbf{r}$, requires measuring the probe's coherence, which is the price of the single-setting design. The two protocols are complementary: the single-setting design is preferable when the Hamiltonian can be modified and the coherence measured, whereas the multi-setting design is the natural choice when the probe thermalizes before any manipulation and only populations are accessible.

\section{Self-Calibrating Coupling and Time Estimation} 
\label{sec:S-CQCaTE}

\subsection{Two-probe design}
\label{sec:unitary design}

Following the quantum thermometry example, we consider a related problem: the simultaneous estimation of a coupling and a time in a Hamiltonian time-evolution description. The unitary model is defined as $\rho(g,t)=e^{-itgH}\,\rho_0\,e^{itgH}$ ($\hbar=1$), where $g$ is a coupling and $t$ a time. For any initial state $\rho_{0}$, $\rho(g,t)$ depends only on the product $ x = tg $ and not on $t$ and $g$ separately. Let $Q_x$ be the QFI for the parameter $x$; for a pure initial state $|\psi_0\rangle$, $Q_x=4\left(\langle H^2\rangle-\langle H\rangle^2\right),$ that is independent of $x$ \cite{liu2015quantum}. Similarly to Sec.\ref{sec:AQT}, for separate models $\rho(g,t)$ and $\rho(g+\epsilon,t)$, with $\epsilon$ a known shift in the coupling, we have
\begin{equation}
    \mathcal{I}=Q_x
    \begin{pmatrix}
      t^2 & g\,t\\
      g\,t & g^2
    \end{pmatrix},
    \qquad
    \mathcal{I}_\epsilon=Q_x
    \begin{pmatrix}
      t^2 & (g+\epsilon)\,t\\
      (g+\epsilon)\,t & (g+\epsilon)^2
    \end{pmatrix}
\end{equation}
Both matrices are singular,
\begin{equation}
  \det\mathcal{I}=\det\mathcal{I}_\epsilon=0,\qquad
  \Tr\mathcal{I}=Q_x\,(g^2+t^2),\qquad
  \Tr\mathcal{I}_\epsilon=Q_x\big[(g+\epsilon)^2+t^2\big],
\end{equation}
with eigenvalues and eigenvectors \footnote{Since $g$ and $t$ have inverse dimensions ($\hbar=1$), traces, eigenvalues and eigenvectors depend on the choice of units, e.g. $t$ in units of a reference time $t_0$ and $g$ in units of $t_0^{-1}$. The rank of the QFI matrix, and hence the sloppiness of the model, does not.}
\begin{align}
  \lambda_+&=Q_x\,(g^2+t^2),
  &\vv_+&=\frac{1}{\sqrt{g^2+t^2}}\begin{pmatrix}t\\g\end{pmatrix},\\[4pt]
  \lambda_-&=0,
  &\vv_-&=\frac{1}{\sqrt{g^2+t^2}}\begin{pmatrix}-g\\t\end{pmatrix},\\[4pt]
  \lambda^{\epsilon}_+&=Q_x\big[(g+\epsilon)^2+t^2\big],
  &\vv^{\epsilon}_+&=\frac{1}{\sqrt{(g+\epsilon)^2+t^2}}
     \begin{pmatrix}t\\g+\epsilon\end{pmatrix},\\[4pt]
  \lambda^{\epsilon}_-&=0,
  &\vv^{\epsilon}_-&=\frac{1}{\sqrt{(g+\epsilon)^2+t^2}}
     \begin{pmatrix}-(g+\epsilon)\\t\end{pmatrix}.
\end{align}
Each quantum statistical model is therefore sloppy: any variation of $(g,t)$ along $\vv_-$ (respectively $\vv^{\epsilon}_-$), at fixed $gt$ (respectively $(g+\epsilon)t$), leaves the state unchanged, and only the accumulated phase can be estimated. As in the thermal case, the shift $\epsilon$ only modifies $\lambda^{\epsilon}_+$ and rotates the eigenvectors, but this is enough to remove the sloppiness in the composite model. Indeed considering the composite model $\varrho_\mu(g,t)=\rho(g,t)\otimes\rho(g+\epsilon,t)$,
\begin{equation}
    \label{eq:composite model unitary qfi}
    \mathcal{I}_{\mu}=\mathcal{I}[\varrho_\mu(g,t)]
    =\mathcal{I}[\rho(g,t)]+\mathcal{I}_\epsilon[\rho(g+\epsilon,t)]
\end{equation}
we have a QFIM defined as
\begin{align}
    \mathcal{I}_{\mu}=Q_x
    \begin{pmatrix}
      2t^2 & t\,(2g+\epsilon)\\[2pt]
      t\,(2g+\epsilon) & g^2+(g+\epsilon)^2
    \end{pmatrix},
\end{align}
Its determinant and trace are
\begin{equation}
    \det(\mathcal{I}_{\mu})=Q_x^2\,\epsilon^2\,t^2,\qquad
    \Tr(\mathcal{I}_{\mu})=Q_x\big[2t^2+g^2+(g+\epsilon)^2\big],
\end{equation}
so that $\mathcal{I}_{\mu}$ is not sloppy whenever $\epsilon\neq0$, $t\neq0$ and $Q_x\neq0$, with the last condition that means that $\left[\rho_{0},H\right]$. Accordingly, none of its eigenvalues vanish:
\begin{align}
    \lambda^{\mu}_+&=\frac{Q_x}{2}\,(S+R),
    &\vv^{\mu}_+&=\frac{1}{\sqrt{2R(R+G)}}\begin{pmatrix}R+G\\2K\end{pmatrix},\\[4pt]
    \lambda^{\mu}_-&=\frac{Q_x}{2}\,(S-R),
    &\vv^{\mu}_-&=\frac{1}{\sqrt{2R(R-G)}}\begin{pmatrix}G-R\\2K\end{pmatrix},
\end{align}
where now (for $K\neq0$)
\begin{align}
    &S\equiv 2t^2+g^2+(g+\epsilon)^2=\Tr(\mathcal{I}_{\mu})/Q_x, \nonumber\\
    &R\equiv\sqrt{S^2-4\epsilon^2t^2}=\sqrt{G^2+4K^2}, \nonumber\\
    &G\equiv 2t^2-g^2-(g+\epsilon)^2
       =\big((\mathcal{I}_{\mu})_{gg}-(\mathcal{I}_{\mu})_{tt}\big)/Q_x, \nonumber\\
    &K\equiv t\,(2g+\epsilon)=(\mathcal{I}_{\mu})_{gt}/Q_x.
\end{align}
For $\epsilon\to0$ one recovers $\vv^{\mu}_\pm\to\vv_\pm$ and $\lambda^{\mu}_+\to2\lambda_+$, while, to leading order, $\lambda^{\mu}_-\simeq\frac{Q_x\,\epsilon^2t^2}{2(g^2+t^2)}$: the information along the formerly sloppy direction grows quadratically with the shift. Compared to the thermal qubit, $\mathcal{I}_{\mu}$ is now polynomial in $(g,t,\epsilon)$, since $Q_x$ does not depend on $x$, and $\det(\mathcal{I}_{\mu})\propto t^2$ vanishes at $t=0$, where the state carries no information on $g$. Moreover, the generators of $g$ and $t$ \cite{liu2015quantum} on the composite state, $G_{g}=t\,(H\otimes\mathbb{1}+\mathbb{1}\otimes H)$ and $G_{t}=g\,H\otimes\mathbb{1}+(g+\epsilon)\,\mathbb{1}\otimes H$, commute. Consequently $\Tr\big(\varrho_\mu\,[\mathcal{L}_g,\mathcal{L}_t]\big)=0$ and the multiparameter quantum Cram\'er--Rao bound is attainable, with
\begin{equation}
    \mathcal{I}_{\mu}^{-1}=\frac{1}{Q_x\,\epsilon^2t^2}
    \begin{pmatrix}
      g^2+(g+\epsilon)^2 & -t\,(2g+\epsilon)\\[2pt]
      -t\,(2g+\epsilon) & 2t^2
    \end{pmatrix}.
\end{equation}
All these results also hold for every mixed initial state $\rho_0$, provided that $Q_x$ is explicitly calculated. Overall, as for the thermal qubit, tensoring two sloppy unitary models with a known shift in the coupling removes the sloppiness and enables the joint estimation of the coupling and the interaction time. A known time offset, $\Tilde{\varrho}_{\mu}(g,t)=\rho(g,t)\otimes\rho(g,t+\tau)$, works analogously, with $\det\Tilde{\mathcal{I}}_{\mu}=Q_x^2\tau^2g^2$, giving the bounds
\begin{equation}
  \label{eq:time offset bounds}
  M\operatorname{Var}(\hat g)\geq\frac{2}{Q_x\tau^2},\qquad
  M\operatorname{Var}(\hat t)\geq\frac{t^2+(t+\tau)^2}{Q_xg^2\tau^2} \, ,
\end{equation}
with $M=N/2$, and provides the simplest implementation: the experiment is repeated with an additional known time $\tau$. Two probes with a known coupling offset thus provide a self-calibrating benchmark for estimating the coupling strength and duration of a unitary model. 

In practice, a first experimental implementation of this model could be related to quantum computation, distinguishing whether an error in the rotation angle of a qubit gate $e^{-igtH}$ originates from a miscalibrated coupling or from a timing error. The model directly applies to any spin system with $H = S_{z}$ or to any rescaled Hamiltonian $g H$, such as a quantum rotor model or a spin chain model without a magnetic field (see, for example, the Ising model, the XY-chain model, or the Heisenberg models).

\subsection{Attainability, estimators and optimal offset}
\label{sec:unitary estimators}

For a general initial probe $\rho_{0}$, the compatibility of the model follows from the structure of the SLDs. In the multi-setting design, each probe encodes a single phase $x_1=gt$ and $x_2=(g+\epsilon)t$, with SLD $\mathcal{L}_j$ acting on probe $j$ only, so that the SLDs of $g$ and $t$, $\mathcal{L}_g=t(\mathcal{L}_1+\mathcal{L}_2)$ and $\mathcal{L}_t=g\,\mathcal{L}_1+(g+\epsilon)\,\mathcal{L}_2$, commute for any $\rho_0$. Then, the multiparameter Cramer-Rao bound is attained by local measurements for each $x_{j}$ as $M\operatorname{Var}(\hat x_j)\to1/Q_x$. This leads to the estimation of the coupling and time as $\hat t=\frac{\hat x_2-\hat x_1}{\epsilon}$, and $\hat g=\frac{\epsilon\,\hat x_1}{\hat x_2-\hat x_1}$. Intuitively, the coupling offset acts as a clock, since the phase difference $x_2-x_1=\epsilon t$ does not depend on $g$. Different values of the shift $\epsilon$ lead to different precision bounds. The bound on $g$ is minimized at $\epsilon=-2g$, where $(\mathcal{I}_{\mu})_{gt}=Q_xt(2g+\epsilon)$ vanishes and $g$ is estimated as if $t$ were known, $M\operatorname{Var}(\hat g)\geq1/(2Q_xt^2)$; the sum of the two relative bounds is minimized at $\epsilon=-4g$, with value $3/(4Q_xx^2)$; for $|\epsilon|\gg|g|$ the offset probe calibrates $t$ exactly, and the bound on $g$ tends to $1/(Q_xt^2)$, that of a single probe with known time.

\subsection{Single-setting alternative and compatibility}
\label{sec:unitary single}

As for the gap-agnostic quantum thermometry, also for the self-calibrating coupling and time protocol, it is possible to remove sloppiness within a single-setting design, adding a known term  $\epsilon K$ to the Hamiltonian, as $\rho(g,t)=e^{-it(gH+\epsilon K)}\rho_0\,e^{it(gH+\epsilon K)}$. For pure probes, defining as $A_{g} = \int_{0}^{t} e^{-is(gH+\epsilon K)} H e^{is(gH+\epsilon K)} ds$ and $A_{t} = gH+\epsilon K$ we have $|\partial_g\psi\rangle=-iA_{g}|\psi\rangle$ and $|\partial_t\psi\rangle=-iA_t|\psi\rangle$, so that $\mathcal{U}_{gt}=-2i\,\langle[A_g,A_t]\rangle$. If $[A_g, A_t]=0$ and $A_g$ are not proportional to $A_t$ on the support of the probe, the model is compatible; otherwise, for $[A_g, A_t]\neq0$, as for a transverse drive on a qubit, the model may become non-sloppy, but is in general incompatible \cite{cavazzoni2026quantum}.

% ***Optimization over the states***

\section{Source Localization with a Sensor Network}
\label{sec:localization}

As a third example, we discuss the localization of a signal source using a network of quantum sensors. Particularly, we consider a point-like source located at $\mathbf{R}(r,\theta,\phi)=r\,\hat{\mathbf{e}}_r(\theta,\phi)$, with $\hat{\mathbf{e}}_r=(\sin\theta\cos\phi,\,\sin\theta\sin\phi,\,\cos\theta)$, whose coordinates $\boldsymbol{\xi}=(r,\theta,\phi)$ have to be estimated \footnote{The use of spherical coordinates is preferred to the use of Cartesian coordinates because of the symmetry of the problem, but leads to the same results.}. In this example, the parameter space of the statistical model is the three-dimensional space $\mathbb{R}^{3}$. Since the source emits an isotropic signal, a sensor placed at $\mathbf{s}_j$ is affected only by the distance between the source and the sensor $d_j=|\mathbf{R}-\mathbf{s}_j|$, i.e., its state is $\rho_j(\boldsymbol{\xi})=\rho_j(d_j)$: the state of the sensor depends only on an effective combination of the source coordinates, rather than on $(r,\theta,\phi)$ separately. 

\paragraph{Single sensor.} For a sensor at the origin, $d_1=r$ and the state depends only on $r$. The QFI matrix with respect to $(r,\theta,\phi)$ is then
\begin{equation}
    \mathcal{I}=Q_1
    \begin{pmatrix}
      1&0&0\\
      0&0&0\\
      0&0&0
    \end{pmatrix},
    \qquad
    \det\mathcal{I}=0,\qquad \Tr\mathcal{I}=Q_1,
\end{equation}
with eigenvalues $\lambda_1=Q_1$ and $\lambda_2=\lambda_3=0$, and eigenvectors $(1,0,0)^{\mathsf T}$, $(0,1,0)^{\mathsf T}$ and $(0,0,1)^{\mathsf T}$. $\lambda_1=Q_1$ represents the information about the distance $r$ of the source from the sensor, and the other two eigenvalues refer to the information about $\theta$ and $\phi$. This means that the model is sloppy and the QFI matrix has rank one: any local displacement that changes the values of $\theta$ and $\phi$ but leaves $r$ unchanged cannot be sensed. Globally, this corresponds to the source's displacements on the sphere of radius $r$ centered at the sensor. The same holds for a sensor at a generic position $\mathbf{s}_j$, where by chain rule  
\begin{equation}
  \label{eq:QFIM single sensor}
  \mathcal{I}^{(j)}=Q_j\,\mathbf{g}_j\mathbf{g}_j^{\mathsf T},
  \qquad Q_j \neq 0
  \qquad
  \mathbf{g}_j=\nabla_{\boldsymbol{\xi}}\,d_j=J^{\mathsf T}\hat{\mathbf{n}}_j
  =\begin{pmatrix}
    \hat{\mathbf{n}}_j\cdot\hat{\mathbf{e}}_r\\
    r\,\hat{\mathbf{n}}_j\cdot\hat{\mathbf{e}}_\theta\\
    r\sin\theta\,\hat{\mathbf{n}}_j\cdot\hat{\mathbf{e}}_\phi
  \end{pmatrix},
\end{equation}
where $\hat{\mathbf{n}}_j=(\mathbf{R}-\mathbf{s}_j)/d_j$ is the unit vector that points from the sensor to the source and $J=\partial\mathbf{R}/\partial\boldsymbol{\xi} =(\hat{\mathbf{e}}_r,\,r\,\hat{\mathbf{e}}_\theta,\,r\sin\theta\,\hat{\mathbf{e}}_\phi)$ is the Jacobian of the spherical coordinates. Eq.\eqref{eq:QFIM single sensor} implies that, independently of the position of the sensor, any QFIM has rank one, with the non-zero eigenvalue being $Q_j|\mathbf{g}_j|^2$, and eigenvector $\mathbf{g}_j/|\mathbf{g}_j|$. All the displacements of the source tangent to the sphere of radius $d_j$ centered on the sensor cannot be sensed \footnote{Since $r$ and the angles have different dimensions, the non-zero eigenvalue and its eigenvector depend on the choice of coordinates, while the rank and the null space do not. The same results can, for example, be obtained using Cartesian coordinates $(x,y,z)$.}. A single sensor can therefore estimate only its distance from the source, and not its angular variables $(\theta,\phi)$. 

\paragraph{Sensor network.} In this example, the multi-setting design applies naturally considering a network of quantum sensors. In this specific example, the control is the position of the sensors. For $N$ independent sensors, the global state is $\varrho_\mu(\boldsymbol{\xi})=\bigotimes_{j=1}^N\rho_j(d_j)$, and the QFI matrix is the sum of the single-sensor ones,
\begin{equation}
  \label{eq:QFIM network}
  \mathcal{I}_{\mu}=\sum_{j=1}^N Q_j\,\mathbf{g}_j\mathbf{g}_j^{\mathsf T}
  =J^{\mathsf T}\Big(\sum_{j=1}^N Q_j\,\hat{\mathbf{n}}_j\hat{\mathbf{n}}_j^{\mathsf T}\Big)J .
\end{equation}
Since the rank of the QFIM associated with a specific sensor is rank-one, the rank of $\mathcal{I}_{\mu}$ equals the number of linearly independent vectors $\hat{\mathbf{n}}_j$, and cannot exceed $N$. Therefore, in the most general case, at least three sensors are needed to identify $(r,\theta,\phi)$. With only two sensors, the model is again sloppy, with a single null direction. The null direction, which leaves the distance between the source and the two sensors unchanged, is mathematically expressed as $J^{-1}(\hat{\mathbf{n}}_1\times\hat{\mathbf{n}}_2)$ and corresponds to a rotation of the source about an imaginary axis that connects the two sensors. With three non-collinear sensors,
\begin{equation}
  \label{eq:det network}
  \det(\mathcal{I}_{\mu})
  =Q_1Q_2Q_3\,(\det J)^2\,\big[\det(\hat{\mathbf{n}}_1,\hat{\mathbf{n}}_2,\hat{\mathbf{n}}_3)\big]^2
  =Q_1Q_2Q_3\,r^4\sin^2\theta\,
  \big[\hat{\mathbf{n}}_1\cdot(\hat{\mathbf{n}}_2\times\hat{\mathbf{n}}_3)\big]^2,
\end{equation}
which is non-zero whenever the source does not lie in the plane defined by the three sensors \footnote{The factor $\sin^2\theta$ reflects the coordinate singularity of the spherical parameterization at $\theta=0,\pi$, where $\phi$ is undefined, and not a sloppiness of the model, and is indeed related to the Jacobian $J$, and not to the determinant of the QFIM. This apparent singularity of the statistical model can be removed by working in Cartesian coordinates.}. If the triple product is zero, the source's localization is impossible; otherwise, the greater the volume spanned by the three vectors ${\mathbf{n}}_{j}$, the higher the estimation precision. In localizing the position of a signal source, the natural figure of merit is the mean square localization error $\mathbb{E}|\hat{\mathbf{R}}-\mathbf{R}|^2$. Since $\delta\mathbf{R}=J\,\delta\boldsymbol{\xi}$, it corresponds to the weighted bound $\Tr[W\operatorname{Cov}(\hat{\boldsymbol{\xi}})]\geq\Tr[W(\mathcal{I}_{\mu})^{-1}]/M$ with $W=J^{\mathsf T}J=\mathrm{diag}(1,r^2,r^2\sin^2\theta)$. Introducing $\mathbf{m}_1=(\hat{\mathbf{n}}_2\times\hat{\mathbf{n}}_3)/V$, $\mathbf{m}_2=(\hat{\mathbf{n}}_3\times\hat{\mathbf{n}}_1)/V$ and $\mathbf{m}_3=(\hat{\mathbf{n}}_1\times\hat{\mathbf{n}}_2)/V$, with $V=\hat{\mathbf{n}}_1\cdot(\hat{\mathbf{n}}_2\times\hat{\mathbf{n}}_3)$, one has $\big(\sum_jQ_j\hat{\mathbf{n}}_j\hat{\mathbf{n}}_j^{\mathsf T}\big)^{-1} =\sum_j\mathbf{m}_j\mathbf{m}_j^{\mathsf T}/Q_j$, and therefore
\begin{equation}
  \label{eq:localization bound}
  M\,\mathbb{E}|\hat{\mathbf{R}}-\mathbf{R}|^2\geq\Tr\big[W(\mathcal{I}_{\mu})^{-1}\big]
  =\frac{1}{V^2}\left(\frac{|\hat{\mathbf{n}}_2\times\hat{\mathbf{n}}_3|^2}{Q_1}
  +\frac{|\hat{\mathbf{n}}_3\times\hat{\mathbf{n}}_1|^2}{Q_2}
  +\frac{|\hat{\mathbf{n}}_1\times\hat{\mathbf{n}}_2|^2}{Q_3}\right).
\end{equation}
with a bound that diverges as $1/V^2$ when the source approaches the plane of the sensors. The SLD of the network are $\mathcal{L}_a=\sum_j(\partial_ad_j)\,\mathcal{L}_{d_j}$, with $a\in\{r,\theta,\phi\}$ and $\mathcal{L}_{d_j}$ the SLD of the sensor $j$ with respect to $d_j$. Additionally, since the rank of the QFIM of each sensor is one, the multi-setting design is compatible (see Sec.\ref{sec:compatibility}). Consequently, the bound can be achieved with three local measurements, each optimal for the distance $d_j$ between the sensor and the source. Since the QFI matrix is a local quantity, using three sensors guarantees local, not global, identifiability of the source's position. In principle, three sensors cannot distinguish between the source and its mirror image with respect to the plane of the sensors because the two positions are associated with the same distances to all three sensors.  This discrete ambiguity, well known in trilateration, is removed by a fourth sensor out of that plane or by prior knowledge of the half-space containing the source.

\section{Many-body Hamiltonians and Super-extensive Sloppiness Removal}
\label{sec:many-body}

% Following similar calculations of gap agnostic...

We conclude the extensive explanation of the examples provided in the main text with some analytical examples related to many-body Hamiltonians: (i) ground state of the transverse-field XY chain and (ii) commuting Ising chain with GHZ probes. With these two examples, we provide both a static and a dynamic application of our protocol to many-body Hamiltonians to quantify the effects of interactions and entanglement in the systematic elimination of sloppiness.

\subsection{Transverse-field XY chain}

For the first model, we consider $N$ spins with periodic boundary conditions associated with a transverse-field XY spin chain Hamiltonian of the form
\begin{equation}
  \label{eq:H XY field}
  H=\sum_{j=1}^{N}\big[J_x\sigma^x_j\sigma^x_{j+1}+J_y\sigma^y_j\sigma^y_{j+1}\big]
  +h\sum_{j=1}^{N}\sigma^z_j,
  \qquad \boldsymbol\theta=(J_x,J_y,h),
\end{equation}
The ground state in the even-parity sector is analytically attainable \cite{zanardi2007information, alvarez2017quantum} and reads
\begin{equation}
  \label{eq:GS XY field}
  |\psi_0\rangle = \prod_{k>0} \ket{\psi_{k}} = \prod_{k>0}\Big(\cos\frac{\theta_k}{2}-i\sin\frac{\theta_k}{2}\,
  c_k^\dagger c_{-k}^\dagger\Big)|\boldsymbol0\rangle,
  \qquad \tan\theta_k=\frac{\Gamma_k}{\varepsilon_k},
\end{equation}
with $c_{k}^\dagger$ fermions creator operator, momenta $k=(2m-1)\pi/N$ with $m=1,\dots,N/2$, $\varepsilon_k=2(J_x+J_y)\cos k+2h$ and $\Gamma_k=2(J_x-J_y)\sin k$. Eq.\eqref{eq:GS XY field} is a tensor product of qubit-like states with Bloch angles $\theta_k$. For a pure product state the QFIM is additive over the modes and, for each factor $|\psi_k\rangle$, $|\partial_\mu\psi_k\rangle=(\partial_\mu\theta_k/2)\big[-\sin(\theta_k/2)|0_k\rangle-i\cos(\theta_k/2)|2_k\rangle\big]$, with $|2_k\rangle=c_k^\dagger c_{-k}^\dagger|0_k\rangle$, so that $\langle\psi_k|\partial_\mu\psi_k\rangle=0$ and $4\langle\partial_\mu\psi_k|\partial_\nu\psi_k\rangle=\partial_\mu\theta_k\,\partial_\nu\theta_k\in\mathbb{R}$. The corresponding QFI with respect to the parameters $\boldsymbol\theta$ is 
\begin{equation}
  \label{eq:QFIM XY field}
  \mathcal{I}=\sum_{k>0}\nabla\theta_k\,\nabla\theta_k^{\mathsf T},
  \qquad
  \nabla\theta_k=\frac{\varepsilon_k\nabla\Gamma_k-\Gamma_k\nabla\varepsilon_k}{\varepsilon_k^2+\Gamma_k^2} \, ,
\end{equation}
with each $\theta_k$ that depends on the ratio of two linear functions of $\boldsymbol\theta$, and $\mathcal{I}\boldsymbol\theta=0$.
Explicitly, $\nabla\varepsilon_k=2(\cos k,\cos k,1)$ and $\nabla\Gamma_k=2\sin k\,(1,-1,0)$ give $\nabla\theta_k=4\sin k\,(h+2J_y\cos k,\,-h-2J_x\cos k,\,J_y-J_x)^{\mathsf T}/(\varepsilon_k^2+\Gamma_k^2)$, orthogonal to $\boldsymbol\theta$ for every $k$; for $J_x\neq J_y$ these vectors span the plane orthogonal to $\boldsymbol\theta$, the only blind direction. The ground state is real; the model is compatible and has a null Uhlmann matrix, $\mathcal{U} = 0$. Considering a multi-setting design with a known  field shift $\epsilon$, the perturbative result of the main text with $\mathbf{v}=\boldsymbol\theta/|\boldsymbol\theta|$ gives, for the smallest eigenvalue of $\mathcal{I}_\mu$,
\begin{equation}
  \label{eq:lambda min XY}
  \lambda_{\min}\simeq\nu(1-\nu)\,\epsilon^2\,\frac{\mathcal{I}_{hh}}{|\boldsymbol\theta|^2},
  \qquad
  \mathcal{I}_{hh}=\sum_{k>0}\frac{4\Gamma_k^2}{(\varepsilon_k^2+\Gamma_k^2)^2}.
\end{equation}
Generally, $\mathcal{I}_{hh}$ is extensive, but at the critical point $h=J_x+J_y$, instead, the modes close to $k=\pi$, with $k=\pi-q$ and $q=(2j-1)\pi/N$, give $\varepsilon_k\simeq(J_x+J_y)q^2$ and $\Gamma_k\simeq2(J_x-J_y)q$, so that $(\partial_h\theta_k)^2\simeq1/[(J_x-J_y)q]^2$ and, using $\sum_{j\geq1}(2j-1)^{-2}=\pi^2/8$, leading to
\begin{equation}
  \label{eq:Fhh critical}
  \mathcal{I}_{hh}\simeq\frac{N^2}{8\,(J_x-J_y)^2}.
\end{equation}
The information recovered along the previously blind direction thus scales as $N^2$ at the critical point, rather than $N$ away from it \cite{zanardi2006ground}. From a practical point of view, the expansion requires $\epsilon$ to be small compared with the width of the critical region, $\lvert \epsilon \rvert \ll \pi|J_x-J_y|/N$, to have each probe in the multi-setting design close to the critical point.

\subsection{Commuting Ising Chain with GHZ Probes}

After the ground-state metrology of the XY spin chain, we also consider a dynamic many-body example. Particularly, we focus on the Hamiltonian of a quantum Ising model with a longitudinal magnetic field for $N$ ($N \geq 4$, $N$ even) spins with periodic boundary conditions in the form 
\begin{equation}
  \label{eq:H ZZ}
  H=\theta_1\sum_{i=1}^{N}\sigma_i^z+\theta_2\Big(\sum_{i=1}^{N}\sigma_i^z+g\sum_{i=1}^{N}\sigma_i^z\sigma_{i+1}^z\Big)=h\,M+J\,C,
  \qquad \boldsymbol\theta=(\theta_1,\theta_2),
\end{equation}
with $M=\sum_i\sigma^z_i$, $C=\sum_i\sigma^z_i\sigma^z_{i+1}$, $h=\theta_1+\theta_2$ and $J=g\theta_2$. We consider a dynamical probe in the form $|\psi_{\boldsymbol\theta}\rangle=e^{-iH(\boldsymbol\theta)t}|\mathrm{GHZ}\rangle$, with $|\mathrm{GHZ}\rangle=\nicefrac{(|{\uparrow\cdots\uparrow}\rangle+|{\downarrow\cdots\downarrow}\rangle)}{\sqrt2}$. As the terms of $H$ commute, $e^{-iHt}=e^{-i\theta_1tM}\,e^{-i\theta_2t(M+gC)}$, so that $|\partial_a \psi_{\boldsymbol\theta}\rangle=-it\,G_a |\psi_{\boldsymbol\theta}\rangle$ with $G_1=M$ and $G_2=M+gC$, and then 
\begin{equation}
    \label{eq:QFIM generators ZZ}
    \mathcal{I}_{ab}=4t^2\big(\langle G_a G_b \rangle-\langle G_a \rangle\langle G_b \rangle\big) \, .
\end{equation}
Explicitly, the QFIM is 
\begin{equation}
  \label{eq:QFIM GHZ ZZ}
  \mathcal{I}_{\ket{GHZ}}=4N^2t^2\begin{pmatrix}1&1\\1&1\end{pmatrix},
  \qquad \lambda_{\max}=8N^2t^2,\quad \lambda_{\min}=0,
\end{equation}
with eigenvectors $\vv_+ = (1,1)/\sqrt2$ and $\vv_- = (1,-1)/\sqrt2$, showing both sloppiness and a Heisenberg scaling \cite{giovannetti2006quantum}. For comparison, the product probe $|+\rangle^{\otimes N} = (\left[ \nicefrac{\left( \ket{\downarrow} + \ket{\uparrow} \right)}{\sqrt{2}}\right]^{\otimes N}$ has $\mathrm{Var}\,M=\mathrm{Var}\,C=N$ and $\mathrm{Cov}(M,C)=0$, hence
\begin{equation}
  \label{eq:QFIM plus ZZ}
  \mathcal{I}_{|+\rangle^{\otimes N}}=4Nt^2\begin{pmatrix}1&1\\1&1+g^2\end{pmatrix},
  \qquad \lambda_{\pm}=2Nt^2\Big[2+g^2\pm\sqrt{4+g^4}\Big]\simeq\big\{8Nt^2,\;2g^2Nt^2\big\},
\end{equation}
where the last expression holds for $g\ll1$. Then, in this setup, a GHZ state trades an Heisenberg scaling for a sloppy configuration. Since Eq.\eqref{eq:QFIM generators ZZ} does not depend on $\boldsymbol\theta$, any design based on known shifts of $\boldsymbol\theta$ gives $\mathcal{I}_\mu \propto \mathcal{I}_{\ket{GHZ}}$ and $\lambda_{\min}=0$: unlike the scale-invariant null direction $\boldsymbol\theta$ of the previous examples, $(1,-1)$ does not rotate under a shift. The rank is instead restored by changing the probe. Any two-branch cat state $\ket{c}=\nicefrac{(|\boldsymbol s\rangle+|\boldsymbol s'\rangle)}{\sqrt{2}}$, gives the rank-one matrix $t^2\,\Delta\mathbf{G}\,\Delta\mathbf{G}^{\mathsf T}$, where $\Delta G_a$ is the difference between the eigenvalues of $G_a$ on the two branches. The GHZ state has $\Delta\mathbf{G}=2N(1,1)$, whereas $|\chi\rangle=\nicefrac{(|{\uparrow\uparrow\cdots\uparrow}\rangle+|{\uparrow\downarrow\cdots\uparrow\downarrow}\rangle)}{\sqrt2}$ has $\Delta\mathbf{G}=N(1,1+2g)$, i.e. it encodes $\theta_1+(1+2g)\theta_2$. Alternating the two probes with weights $\nu$ and $1-\nu$ gives
\begin{equation}
  \label{eq:QFIM mix ZZ}
  \mathcal{I}_\mu=N^2t^2\bigg[4\nu\begin{pmatrix}1&1\\1&1\end{pmatrix}+(1-\nu)\begin{pmatrix}1&1+2g\\1+2g&(1+2g)^2\end{pmatrix}\bigg],
  \qquad \det\mathcal{I}_\mu=16\,\nu(1-\nu)\,g^2N^4t^4,
\end{equation}
and, for $g\ll1$, $\lambda_{\min}(\mathcal{I}_\mu)\simeq8\nu(1-\nu)\,g^2N^2t^2/(1+3\nu)$. This is a super-extensive sloppiness removal, larger by a factor $O(N)$ than the product-state value $2g^2Nt^2$ of Eq.\eqref{eq:QFIM plus ZZ}. Indeed, both criticality and entanglement led to a super-extensive reduction of sloppiness, demonstrating the advantage of quantum phenomena in our proposed protocol.

\section{Additive symmetries: phases in series and a Hamiltonian-agnostic alternative to scrambling}
\label{sec:phases}

We now consider the first additional example of this Supplementary Material, which is related to standard scrambling procedures: two phases generated by the same $H$ in series, $|\psi(\phi_1,\phi_2)\rangle=e^{-i\phi_2H}e^{-i\phi_1H}|\psi_0\rangle=e^{-i(\phi_1+\phi_2)H}|\psi_0\rangle$. According to Eq.\eqref{eq:QFIM pure states multi supp} the QFIM with respect to the two phases $\phi_{1}$ and $\phi_{2}$ is 
\begin{equation}
  \label{eq:QFIM phases}
  \mathcal{I}=Q\begin{pmatrix}1&1\\1&1\end{pmatrix},\qquad Q=4\big(\langle H^2\rangle-\langle H\rangle^2\big),
\end{equation}
for every initial pure state \footnote{For mixed states, $Q$ is the QFI of the unitary family generated by $H$, as in Sec.\ref{sec:unitary design}.}. The QFIM has rank 1, with an eigenvalue $\lambda_{+} = 2Q$, $\lambda_{-} = 0$ and an eigenvector $\vv_\pm = (1,\pm1)^{\mathsf T}/\sqrt{2}$, so that the state depends only on $x=\phi_1+\phi_2$. Under this condition, a simple shift in a single parameter is insufficient to eliminate sloppiness. Indeed, any multi-setting design with a known shift in the parameters in the form $\phi_1\to\phi_1+\epsilon$ leads to a state that depends on $x+\epsilon$, so that any $\mathcal{I}_\epsilon=\mathcal{I}$ and $\mathcal{I}_{\mu}=\mathcal{I}+\mathcal{I}_\epsilon=2\mathcal{I}$ is singular for every $\epsilon$. In terms of Sec.\ref{sec:perturbative}, $\partial_k\mathbf{v}=0$ and Eq.\eqref{eq:X shift} give $X=0$, so there is no effect on the QFI matrix. To remove sloppiness, we have to consider a copy defined by $|\psi_c(\phi_1,\phi_2)\rangle=e^{-i\phi_2H}e^{-ic\phi_1H}|\psi_0\rangle$, which depends on $x_c=c\phi_1+\phi_2$. For an integer $c\geq0$, the model is obtained by repeating the first operation $ c$ times; $c=0$ corresponds to bypassing it. Importantly, this protocol does not require knowledge of $H$, and can be implemented for any value of $\phi_{1}$. Its QFIM is $\mathcal{I}_c=Q\,(c,1)^{\mathsf T}(c,1)$, and the multi-setting approach leads to
\begin{equation}
  \label{eq:QFIM phases design}
  \mathcal{I}_{\mu}=\mathcal{I}+\mathcal{I}_c=Q\begin{pmatrix}1+c^2&1+c\\1+c&2\end{pmatrix},\qquad
  \det(\mathcal{I}_{\mu})=Q^2(c-1)^2,\qquad
  (\mathcal{I}_{\mu})^{-1}=\frac{1}{Q(c-1)^2}\begin{pmatrix}2&-(1+c)\\-(1+c)&1+c^2\end{pmatrix},
\end{equation}
leading to $M\operatorname{Var}(\hat\phi_1)\geq2/[Q(c-1)^2]$ and $M\operatorname{Var}(\hat\phi_2)\geq(1+c^2)/[Q(c-1)^2]$. Each probe encodes a single phase, $x_1=\phi_1+\phi_2$ and $x_2=c\phi_1+\phi_2$, with SLDs acting on different probes, so that the design is compatible (Sec. \ref{sec:compatibility}). The bounds are attained by estimating each phase with its optimal single-parameter measurement, $M\operatorname{Var}(\hat x_j)\to1/Q$, and by the linear inversion $\hat\phi_1=\frac{\hat x_2-\hat x_1}{c-1}$, $\hat\phi_2=\frac{c\,\hat x_1-\hat x_2}{c-1}$, using as variances the diagonal elements obtained in Eq.\eqref{eq:QFIM phases design}. The bounds associated with the phases depend on the value $c$, with the variance of $\phi_1$ improving as $(c-1)^{-2}$, while the bound on $\phi_2$ tends to $1/Q$. Bypassing the first element, which corresponds to $c=0$, gives $2/Q$ and $1/Q$. A reversal of the first phase, $c=-1$, makes $\mathcal{I}_{\mu}=2Q\,\mathbb{1}$ diagonal, so that each phase is estimated as if the other were known, with $M\operatorname{Var}(\hat\phi_j)\geq1/(2Q)$; unlike passing several times through the element, however, it requires an operation that inverts the sign of the phase or of $H$, e.g.\ a spin echo, and thus some knowledge of $H$. The sum of the two bounds, $(3+c^2)/[Q(c-1)^2]$, is minimized at $c=-3$, which again requires a sign-reversal control, with value $3/(4Q)$, and tends to $1/Q$ for $|c|\to\infty$. The weight matrix $W$ can yield different optimal bounds depending on the weights assigned to each phase. Note that the sign reversal of a parameter, useless against multiplicative symmetries, is a valid control for additive ones. Overall, the design is agnostic to $H$, whereas the optimal measurement of each phase depends, as usual, on $H$ and on the probe.

\paragraph{Comparison with scrambling.} Scrambling \cite{Frigerio2025} inserts a known unitary $S$ between the two elements,
\begin{equation}
    e^{-i\phi_2H}\,S\,e^{-i\phi_1H}=S\,e^{-i\phi_2S^\dagger HS}\,e^{-i\phi_1H},
\end{equation}
so that the two phases are generated by $H$ and $S^\dagger HS$. This procedure, analyzed for qubits in \cite{He2025}, falls into the single-setting defined in Sec.\ref{sec:classes}. The choice of $S$ requires knowledge of $H$, and $S$ affects the Uhlmann matrix and compatibility of the model, which can even be restored under suitable choices \cite{Frigerio2025}. The multi-setting design requires neither, at the price of a second setting, and inherits the compatibility of its components. Additionally, compared to standard single-setting scrambling, tuning the parameter $c$ in the multi-setting design is particularly useful when the weight matrix places particular importance on the rescaled phase (see Eq.\eqref{eq:QFIM phases design}). 

\section{Controls on the input: loss and noise}
\label{sec:loss noise}

The second additional example presented in this Supplementary Material concerns continuous-variable systems. It regards a thermal-loss channel with transmissivity $0 < \eta < 1$ and environmental mean photon number $N_E$ that mixes the probe mode $a$ with an environmental mode $b$, in a thermal state, on a beam splitter: $a\to\sqrt\eta\,a+\sqrt{1-\eta}\,b$. A thermal input, with mean photon number $n$, is mapped onto
a thermal state with
\begin{equation}
  \label{eq:loss output}
  n'=\eta\,n+(1-\eta)\,N_E \, .
\end{equation}
Thermal states are diagonal in the Fock basis, with populations $p_k=n'^k/(n'+1)^{k+1}$, so that the QFI coincides with the Fisher information of photon counting, with  $\partial_{n'}\ln p_k=(k-n')/[n'(n'+1)]$ and $\operatorname{Var}(k)=n'(n'+1)$, the QFI with respect to $n'$ is $1/[n'(n'+1)]$. The QFI matrix with respect to $\boldsymbol\theta=(\eta,N_E)$ is therefore
\begin{equation}
  \label{eq:QFIM loss}
  \mathcal{I}=\frac{\mathbf{g}\,\mathbf{g}^{\mathsf T}}{n'(n'+1)},\qquad
  \mathbf{g}=\nabla n'=(n-N_E,\;1-\eta)^{\mathsf T},
\end{equation}
which has rank one, with blind direction $\mathbf{v}\propto(1-\eta,\,N_E-n)^{\mathsf T}$: loss and noise cannot be estimated separately with a single thermal or vacuum probe. For the vacuum, $n=0$, the state depends on the product $(1-\eta)N_E$. By treating the number of photons in the input as a control, it is possible to reduce the model's sloppiness in a multi-setting design. The control is the known photon number of the input. Two probes with known photon numbers $n_1\neq n_2$ give rank-one matrices with $\mathbf{g}_j=(n_j-N_E,1-\eta)^{\mathsf T}$, and, since $\det(\mathbf{g}_1,\mathbf{g}_2)=(1-\eta)(n_1-n_2)$, one probe in each setting gives 
\begin{equation}
  \label{eq:det loss}
  \det(\mathcal{I}_{\mu})=\frac{(1-\eta)^2(n_1-n_2)^2}{n_1'(n_1'+1)\,n_2'(n_2'+1)},
\end{equation}                                     
This leads to the multiparameter bounds in the form 
\begin{equation}
  \label{eq:bounds loss}
  M\operatorname{Var}(\hat\eta)\geq\frac{n_1'(n_1'+1)+n_2'(n_2'+1)}{(n_1-n_2)^2},\qquad
  M\operatorname{Var}(\hat N_E)\geq\frac{(n_2-N_E)^2\,n_1'(n_1'+1)+(n_1-N_E)^2\,n_2'(n_2'+1)}{(1-\eta)^2(n_1-n_2)^2}.
\end{equation}
These bounds are attained by a parameter-independent photon counting measurement on each probe, and by the transformation $\hat\eta=(\hat n_1'-\hat n_2')/(n_1-n_2)$, $\hat N_E=(\hat n_1'-\hat\eta\,n_1)/(1-\hat\eta)$, with $\hat n_j'$ the mean counts, i.e. the maximum-likelihood estimates of $n_j'$. 

\paragraph{Single setting with a coherent probe.}

A coherent input $|\alpha\rangle$, with $\alpha$ real, is mapped to $D(d)\,\rho_{\rm th}(n_{\rm th})\,D^\dagger(d)$, with $d=\sqrt\eta\,\alpha$, $n_{\rm th}=(1-\eta)N_E > 0 $ and $D(d)=e^{d(a^\dagger-a)}$. The QFIM for this configuration is 
\begin{equation}
  \label{eq:QFIM coherent loss}
  \mathcal{I}=\frac{\nabla n_{\rm th}\,\nabla n_{\rm th}^{\mathsf T}}{n_{\rm th}(n_{\rm th}+1)}
  +\frac{4}{2n_{\rm th}+1}\,\nabla d\,\nabla d^{\mathsf T},
\end{equation}
Since $\nabla d=\big(\alpha/(2\sqrt\eta),0\big)^{\mathsf T}$ points along $\eta$ only, while $\nabla n_{\rm th}=(-N_E,1-\eta)^{\mathsf T}$,
\begin{equation}
  \label{eq:det coherent loss}
  \det\mathcal{I}=\frac{\alpha^2(1-\eta)^2}{\eta\,(2n_{\rm th}+1)\,n_{\rm th}(n_{\rm th}+1)},\qquad
  M\operatorname{Var}(\hat\eta)\geq\frac{\eta\,(2n_{\rm th}+1)}{\alpha^2} \, .
\end{equation}
The displacement carries information about $\eta$ alone and removes sloppiness within a single setting, with a bound on $\eta$ set solely by the displacement, which improves as $\alpha^{-2}$. In the language of Sec. \ref{sec:perturbative}, considering a coherent amplitude leads to a component $X_\perp\neq0$, removing the sloppiness. Additionally, the model is compatible with $\mathcal{U}=0$, showing that in this case it is possible to remove sloppiness in a single setting without trading it for incompatibility. 

\section{Scope and Assumptions of the Protocol}
\label{sec:assumptions}

After explaining the theoretical foundations of our protocol and explicitly deriving the results presented in the main text, we conclude this supplementary material by briefly collecting the scope and assumptions of the protocol.

\begin{enumerate}[label=(\roman*)]

    \item \emph{Reality of the parameter(s)} The proposed single- and multi-setting designs are applicable only to systems whose parameters correspond to physically meaningful quantities, i.e., each controlled parameter must be associated with a physical quantity that can be modified via the controls defined in Sec.\ref{sec:designs}. This requirement ensures that the controls considered correspond to physically implementable operations, as for all the examples proposed in this paper. Nevertheless, the ``reality" condition of the parameters intrinsically restricts the applicability of the method to statistical models defined only through physical quantities. 
    
    \item \emph{Knowledge of the Control(s)} All the theory and the specific implementations presented rely on the knowledge of the controls. This is an approximation, since any physical parameter is intrinsically associated with some degree of uncertainty. This is even more true in experimental applications, as the application of any control is affected by inevitable experimental errors. This simplification is intrinsic throughout the text, as we treat the calibrated controls as exactly known. Nevertheless, the protocol can still be considered experimentally feasible: we can say that the applied control must be associated with an intrinsic uncertainty consistently smaller than that of the unknown parameters. 

    \item \emph{Validity of the controlled model} Apart from implementing the controls needed to eliminate sloppiness, the experimental setup must be sufficiently precise so that, across different realizations of the metrological procedure, the only variations are attributable to the controls and not to any other source. Any source of correlation among the probes breaks the additivity of the QFIM in Eq.\eqref{eq:design QFIM}, leading to different theoretical (and experimental) results. This type of experimental imperfection may arise in experimental setups with common noise or in probes that retain a memory of previous use \cite{morris2022quantifying}.
    
    \item \emph{Global Ambiguities} Since the present protocol is based upon quantum Fisher information theory, it is intrinsically local. This means that it does not address global ambiguities. For example, the present protocol cannot resolve the ambiguity associated with the periodicity $2\pi$ of a phase. Other ambiguities, such as the mirror image of a source with respect to the sensor plane, which cannot be addressed within the three-sensor network, are mitigated by additional settings, such as a fourth sensor. In general, all these ambiguities can be addressed with some prior information, such as restricting the source's position to a specific sector of space or the phase to a given interval within its $2\pi$ periodicity.

    \item \emph{Locality and adaptivity} The locality of quantum estimation theory is also reflected in projecting optimal single- or multi-setting designs, as the quantum Cramér-Rao bound may depend on the parameters themselves (Sec.\ref{sec:AQT}). This suggests the use of adaptive methodologies. In practice, a fraction of the probes can be initially used at a work point $\boldsymbol\theta_0$ and progressively optimized to approach the optimal solution for the actual parameter values $\boldsymbol\theta$. 
    
    \item \emph{Resources and Implementation} Single- and multi-setting designs can be applied in ``parallel" across different probes or ``sequentially" re-initializing $\varrho_{\mu}(\boldsymbol{\theta})$. The two approaches yield the same results but involve different experimental setups and durations. So, from a metrological point of view, the number of resources used is the same. Nevertheless, different procedures may yield different experimental times: the total information is the same, while the experimental duration scales with the number of sequential uses.

    \item \emph{Measurements and Compatibility} The present protocol represents a general solution to sloppiness in quantum metrology and does not mitigate incompatibility (Sec.\ref{sec:compatibility}). Additionally, some protocols (Sec.\ref{sec:unitary single}) may trade sloppiness for incompatibility. Nevertheless, the procedure yields a metrological advantage as, without it, any multiparameter estimation would not be possible. The incompatibility of the parameters \cite{Carollo2019} leads to $C_{Q} \leq C_{\rm H} \leq 2 C_{Q}$, with $C_{Q} = \Tr\left[W\mathcal{I}(\boldsymbol{\theta})^{-1}\right]$, reducing the attainable precision. 
    
\end{enumerate}

\bibliography{references}